\documentclass[
reprint,    % Can use preprint too
nofootinbib, % Move footnotes from refs
aps,
prd,
amsmath,
amssymb,
]{revtex4-2}

\usepackage{graphicx} % Include figure files
\usepackage{dcolumn}  % Align table columns on decimal point
\usepackage{bm}       % Bold math

\usepackage[
colorlinks=true,
citecolor=blue
]{hyperref}
\usepackage{lipsum}
\usepackage{hepunits}
\usepackage{enumitem}
\usepackage{braket}
\usepackage{dsfont}
\usepackage{xcolor}

\usepackage[normalem]{ulem} 

\usepackage[caption=false]{subfig}
\setlist[description]{font=\normalfont\space}

\definecolor{dkblue}{rgb}{0,0,0.5}

\usepackage{xspace}
\newcommand{\Renyi}{R\'enyi\xspace}

\begin{document}

\title{How special is magic in particle scattering?}

\date{\today}

\author{John Gargalionis}
\email{john.gargalionis@adelaide.edu.au}
\affiliation{ARC Centre of Excellence for Dark Matter Particle Physics and CSSM, Department of Physics, Adelaide University, South Australia 5005, Australia}

\author{Christopher David White}
\affiliation{Centre for Theoretical Physics, School of Physical and Chemical Sciences, Queen Mary University of London, 327 Mile End Road, London E1 4NS, UK}
\affiliation{Center for Computational Materials Science, U.S. Naval Research Laboratory, Washington, D.C. 20375, USA}

\author{Christopher David White}
\affiliation{Centre for Theoretical Physics, School of Physical and Chemical Sciences, Queen Mary University of London, 327 Mile End Road, London E1 4NS, UK}
\affiliation{Center for Computational Materials Science, U.S. Naval Research Laboratory, Washington, D.C. 20375, USA}
\email{}

\author{Martin J. White}
\email{martin.white@adelaide.edu.au}
\affiliation{ARC Centre of Excellence for Dark Matter Particle Physics and CSSM, Department of Physics, Adelaide University, South Australia 5005, Australia}

\begin{abstract}
  Various recent works have examined whether the extremisation of quantum information (QI) measures in particle scattering can inform the structure of fundamental physics theories. In this paper, we investigate how such principles can arise, using a toy model of $N$ flavoured scalars interacting through quartic interactions. Upon combining such theories using a Gaussian measure over the possible coupling matrices, we find that for two-dimensional flavour spaces, a broad range of theories produce nearly maximal or minimal magic;
  for higher-dimensional flavour spaces the landscape is more complicated, depending on the number of distinct interactions.
  The results depend mildly on the choice of magic-producing initial state, but we find that maximisation of magic ceases to be natural for higher-dimensional qudits (rather than qubits), and when a large number of distinct interactions are present. Our paper thus provides useful insights and methods for exploring the origin of QI extremisation principles.
\end{abstract}

\maketitle

\section{Introduction}
\label{sec:intro}
There has been much recent interest in applying concepts from the theory of quantum information to high energy physics, through detailed studies of the quantum correlations produced in particle scattering processes. Concepts such as nonstabiliserness and entanglement have been studied in a wide variety of particle scattering and decay processes, in order to define new observables for collider programs, investigate the possible quantum computation of scattering amplitudes, or explore the structure of the quantum information produced in realistic quantum field theories ~\cite{Balasubramanian:2011wt, Seki:2014cgq, Peschanski:2016hgk,Grignani:2016igg,Kharzeev:2017qzs,Fan:2017hcd,Fan:2017mth,Cervera-Lierta:2017tdt,Beane:2018oxh,Rigobello:2021fxw,Low:2021ufv,Liu:2022grf,Fedida:2022izl,Cheung:2023hkq,Carena:2023vjc,Aoude:2024xpx,Low:2024mrk,Low:2024hvn,Thaler:2024anb,McGinnis:2025brt,McGinnis:2025xgt,McGinnis:2025iab,Carena:2025wyh,Liu:2025pny,Hu:2025lua,Sou:2025tyf, Afik:2020onf,Dong:2023xiw,Aoude:2022imd,Fabbrichesi:2021npl,Severi:2021cnj,Afik:2022kwm,Aguilar-Saavedra:2022uye,Fabbrichesi:2022ovb,Afik:2022dgh,Severi:2022qjy,Aguilar-Saavedra:2023hss,Han:2023fci,Simpson:2024hbr,Aguilar-Saavedra:2024hwd,Maltoni:2024csn,ATLAS:2023jzs,ATLAS:2023fsd,CMS:2024hgo,Barr:2024djo,Abel:1992kz,Abel:2025skj,Bechtle:2025ugc,Low:2025aqq,White:2024nuc,Liu:2025frx,Liu:2025qfl,Fabbrichesi:2025ywl,CMS:2025cim,Afik:2025ejh,Aoude:2025jzc,Barr:2022wyq,AshbyPickering:2022umy,Aguilar-Saavedra:2022wam,Aguilar-Saavedra:2022mpg,Fabbri:2023ncz,Aoude:2023hxv,Fabbrichesi:2023cev,Sakurai:2023nsc,Altomonte:2023mug,Afik:2024uif,Aguilar-Saavedra:2024vpd,Aguilar-Saavedra:2024whi,Grabarczyk:2024wnk,Morales:2024jhj,Altomonte:2024upf,Han:2024ugl,Cheng:2024rxi,Subba:2024aut,Subba:2024mnl,Horodecki:2025tpn,DelGratta:2025qyp,Nason:2025hix,Grossi:2024jae,Cheng:2025cuv,Ghodrati:2023uef,Lyu:2025lja,Jha:2026ror,Jha:2026eni,Chu:2026euw,Chu:2026yxm}.

A particularly intriguing line of enquiry concerns the relationship between the symmetries or parameters of field theories, and the pattern of quantum correlations produced by scattering processes in those theories~\cite{Beane:2018oxh,Low:2021ufv,Liu:2022grf,Carena:2023vjc,Liu:2023bnr,Hu:2024hex,Chang:2024wrx,Kowalska:2024kbs,McGinnis:2025brt,Busoni:2025dns,Carena:2025wyh,Hu:2025lua,McGinnis:2025iab,McGinnis:2025xgt,Liu:2025iwh,Li:2026kha,Low:2026evp,Li:2026udy,Kanemura:2026won,Low:2026oyf, Low:2026kxb}. For example, minimisation of entanglement between helicity or flavour degrees of freedom has been shown to lead to emergent symmetries in non-relativistic baryon scattering and two Higgs-doublet models~\cite{Beane:2018oxh,Low:2021ufv,Liu:2022grf,Liu:2023bnr,Carena:2023vjc}. \textit{Maximisation} of entanglement has also been related to interesting properties of two Higgs doublet models, quantum electrodynamics, pure \(\mathrm{SU}(N)\) gauge theory, and Higgs decays~\cite{Liu:2025iwh,Carena:2025wyh,Cervera-Lierta:2017tdt,Nunez:2025dch}. On the other hand, the relationship between emergent symmetry and quantum correlations produced via scattering has been shown to depend on which scattering channels are considered~\cite{Chang:2024wrx,Kowalska:2024kbs}. Ref.~\cite{Thaler:2024anb} related entanglement minimisation to the structure of the Cabibbo-Kobayashi-Maskawa and Pontecorvo-Maki-Nakagawa-Sakata matrices that describe flavour mixing in the quark and lepton sectors. Following these works focussed on entanglement, a number of papers have considered whether some sort of principle related to local or non-local non-stabiliserness can explain the interesting properties of field theories. This includes a revisitation of emergent symmetry in two Higgs doublet models, selection of the correct weak mixing angle and strong coupling constant in the Standard Model, and general studies of the ability of specific field theories to generate non-stabiliserness~\cite{Liu:2025bgw,Robin:2024oqc,Li:2026udy,Chernyshev:2024pqy,Liu:2025qfl,White:2024nuc,Aoude:2025jzc,Gargalionis:2025iqs,Gargalionis:2026onv,Chu:2026yxm,Alvarado:2026owd,Viaux:2026skf,Cao:2026aye,Liu:2026gju,Chen:2026uve}. Non-stabiliserness is attractive to consider because of the crucial role it plays in the efficiency of quantum computation relative to classical techniques~\cite{Bravyi:2004isx,Gottesman:1998hu,Gottesman:1999tea,Aaronson:2004xuh}.

Despite this plethora of studies, there is not yet a consistent principle that explains {\it why} a particular quantum information measure should be extremised at symmetric parameter points, or at the empirically-observed parameter values. Our aim in this paper is to make a first step in this direction by answering a related, but easier, question. Given a quantum field theory in which the parameters are selected according to some probability distribution, how probable or improbable is it that non-stabiliserness will be maximised or minimised in scattering processes?

The typicality of non-stabiliserness has also been studied in ensembles of quantum states, including typical many-body states~\cite{Turkeshi:2023lqu} and random bipartite pure states with prescribed Schmidt spectra~\cite{Iannotti:2025lkb}. Here the ensemble of outgoing states is induced by a probability distribution over Lagrangian couplings, allowing us to study typicality within a specified scattering theory.

We work with a toy example of $N$ interacting complex scalar fields $\phi_i$, where the index $i$ specifies the scalar field {\it flavour}. The latter then corresponds to a $N$-dimensional discrete flavour space in which one can define and calculate various measures of non-stabiliserness in $2\to2$ scattering processes given a Lagrangian density for the scalar fields. By assuming that one has an ensemble of theories with different realisations of the Lagrangian density parameters --- or equivalently that the parameters of a single realisation are chosen from a particular probability distribution --- one can then investigate how typical states of high and low magic are in different realisations of the theory. As we shall see, this setup is already enough to draw relevant conclusions about the possible significance of non-stabiliserness maximisation or minimisation principles, and one can observe qualitative changes to our conclusions as $N$ is increased.

This paper is structured as follows.
In section~\ref{sec:systems-quantities} we introduce the theories, processes, and measures of non-stabiliserness we consider. 
In section~\ref{sec:scalars} we compute those measures for each theory in a particular setup: a single flavour-dependent scattering interaction on a two-dimensional flavour space with fixed input states.
Then in section~\ref{sec:averages}, we examine the distribution of QI measures across our ensemble of theories in the same two-flavour, single-interaction setup. This reveals how minimisation or maximisation of magic can be naturally associated with regions of high probability in the space of possible theories. We proceed to extend the analysis to higher-dimensional flavour spaces and to other initial stabiliser states. In section~\ref{sec:manyH}, we generalise our model to include an arbitrary number of flavour-dependent quartic interactions, and show that this generically decreases the typical amount of magic in the final state. In section~\ref{sec:conclude}, we discuss our results and conclude.

\section{Systems and quantities of interest}\label{sec:systems-quantities}
\subsection{Lagrangian and framework}
We work with theories of $N$ complex scalars $\phi$
\begin{equation}
   {\phi}= \left(\begin{array}{c}
    \phi_1(x)\\\phi_2(x)\\ \vdots \\ \phi_N(x)
    \end{array}\right) .
\end{equation}
We say that the index $i$ specifies the {\it flavour} of the scalar field, so ${\phi}$ lives in {\it flavour space}.
Like spin degrees of freedom, we can think of flavour space as a discrete Hilbert space~\cite{Kowalska:2024kbs}: 
$N=2$ corresponds to qubits in flavour space, $N=3$ to qutrits, and so on.
We assume that the flavour space does not have a tensor product decomposition---and in fact we take $N$ prime, so that is impossible.
Following convention, we will refer to a flavour state for general or unspecified $N$ as a {\it qudit}.

We couple flavoured complex scalar fields through quartic interactions invariant under a global \(\mathrm{U}(1)\) symmetry. The associated conserved charge counts the number of particles minus the number of antiparticles. The most general such Lagrangian density can be written as
\begin{equation}
{\cal L}_{\bf \Lambda}=\partial_\mu \phi^\dag_i \partial^\mu \phi_i -m^2_{i} \phi^\dag_i \phi_i
-\frac{1}{4}\Lambda_{ijkl}\phi^\dag_i\phi^\dag_j\phi_k\phi_l
\label{Ldef}
\end{equation}
with implied sums on repeated indices. The first two terms are the canonically normalised kinetic and mass terms. The remaining term describes quartic self-interactions that potentially change flavour. For all calculations below, we specialise to degenerate scalar masses, $m_i=m$.

The quartic coupling of eq.~\eqref{Ldef} is the most general such term.
Constraints on the coupling tensor $\Lambda_{ijkl}$ arise from symmetry under exchanging pairs of $\phi_i$ fields (or their complex conjugates), as well as reality of the Lagrangian density:
\begin{equation}
    \Lambda_{ijkl}=\Lambda_{jikl}=\Lambda_{ijlk}=\Lambda_{jilk},\quad
    \Lambda_{ijkl}^*=\Lambda_{klij}.
    \label{constraints}
\end{equation}
To count the number of independent real quartic couplings, a convenient method is to regard the quartic term as coupling all possible pairs of fields $\phi_i\phi_j$ with pairs of conjugate fields $\phi_k^\dag \phi_l^\dag$. There are $N(N+1)/2$ of the former pairs, each of which may be coupled to any of the $N(N+1)/2$ of the latter pairs. Thus, the number of independent couplings is
\begin{equation}
n_{\Lambda}=\frac{N^2(N+1)^2}{4},
\label{nlambda}
\end{equation}
which evaluates to 9, 36, 100, 225 for $N=2,3,4,5$ respectively. The constraints of eq.~(\ref{constraints}) must be further supplemented with appropriate positivity conditions, so that the energy of the theory remains bounded from below. With the assumed mass degeneracy, $m_i=m$, the kinetic and mass terms are invariant under global $\mathrm{SU}(N)$ flavour rotations. Such rotations therefore change only the quartic interaction. For generic quartic couplings, the Lagrangian of an individual theory is not invariant:
\begin{equation}
{\cal L}_{\Lambda}({\bf V}\phi)\neq {\cal L}_{\Lambda}(\phi),\quad
{\bf V}\in{\rm SU(N)}.
\label{Lneq}
\end{equation}
Indeed, explicit substitution of this transformation into the interaction term in eq.~(\ref{Ldef}) shows that this is mapped to another instance of the theory, with couplings
\begin{equation}
    \Lambda'_{ijkl}={\bf V}^\dag_{ia}{\bf V}^\dag_{jb}{\bf V}_{ck}{\bf V}_{dl}\Lambda_{abcd}.
    \label{Lambda'}
\end{equation}
It is then interesting to consider an ensemble of such theories with all possible values of the coupling tensor, and where quantities are combined using an SU(N)-invariant measure. Then, SU(N) transformations of the fields map individual theories into other ones, in just such a way that the entire ensemble of theories is globally SU(N) invariant. We will not need to consider the most general set of couplings $\Lambda_{ijkl}$ in what follows. Rather, in sections \ref{s:single-scattering} and \ref{sec:averages} we consider a simplified structure:
\begin{align}
\Lambda_{ijkl} \propto \kappa \mathbf H_{ik} \mathbf H_{jl} + (i \leftrightarrow j)
\end{align}
with $\kappa$ a scalar coupling constant and $\mathbf H$ chosen at random from the unitarily invariant ensemble of traceless Hermitian $N \times N$ complex matrices.\footnote{Although our analysis proceeds generally, this can be motivated by imagining a set of $R$ heavy scalars $\Phi_n$ with an interaction $\mathcal{L} \supset g \Phi_n \phi^\dagger \mathbf{H}^{(n)} \phi$ generating the quartic operator at tree level.}
In Sec.~\ref{sec:manyH} we consider $R$ scattering interactions
\begin{align}
\Lambda_{ijkl} \propto \kappa \sum_{n = 1}^R \mathbf H^{(n)}_{ik} \mathbf H^{(n)}_{jl}
\end{align}
with $\kappa$ again a scalar coupling constant and the $H$ i.i.d. from the same ensemble.
In each case the scaling with the number of flavours $N$ and the number of distinct scattering interactions $R$ is nontrivial; 
we discuss the scaling in the relevant sections. 

\begin{figure}[t]
\centering
    \includegraphics[width=0.3\textwidth]{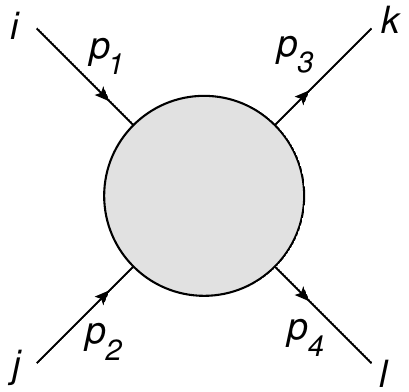}
    \caption{A $2\rightarrow 2$ scattering process of flavoured scalars, carrying 4-momenta $\{p_i\}$.}
    \label{fig:scatter}
\end{figure}

Throughout, we will focus on an example scattering process in these theories, designed to be able to study QI observables associated with the flavour space in the final state:
\begin{equation}
\phi_i(p_1)+\phi_j(p_2)\rightarrow \phi_k(p_3)+\phi_l(p_4).
\label{eq:scatter}
\end{equation}
This is depicted in fig.~\ref{fig:scatter}. In words: two scalar particles with flavours $i$ and $j$ scatter, producing particles of flavours $k$ and $l$ in the final state. The flavour labels refer to a fixed computational basis, chosen consistently for all incoming and outgoing modes and held fixed across the ensemble of interaction couplings. The flavour degrees of freedom associated with the distinct outgoing momentum modes $p_3$ and $p_4$ define qudits $A$ and $B$, respectively.

\subsection{Magic measures}

We consider nonlocal magic of the scattered state---that is, magic minimised under local basis changes on the flavour spaces of the two particles \cite{cao2025gravitationalbackreactionmagical}.
This is motivated 
from a computational point of view:
since magic controls the difficulty of simulations, classical or quantum, one should work in the minimum-magic basis.
It is also natural from a physical point of view, as in elucidating whether processes minimise magic, one should remove spurious magic minimization arising from a choice of basis.
References \cite{Li:2026zum,Liu:2025bgw,Liu:2026gju} note the surprising fact that physical parameters for QED, and the QCD coupling constant, are close to the values that minimise magic in $2 \to 2$ scattering processes. We seek to quantify the magic that cannot be removed by local basis changes. We therefore consider non-local magic, defined by minimising the chosen magic measure over independent local unitary transformations of the two outgoing flavour spaces.

We use three measures of nonlocal magic: antiflatness, the Schmidt-basis second stabiliser \Renyi entropy (Schmidt SSRE) \cite{Leone:2021rzd}, and the non-local minimum relative entropy of non-stabiliserness (NMRE)~\cite{cao2025gravitationalbackreactionmagical,Sierant:2026NMRE,Viscardi:2026oos}.
All three measures are invariant under flavour-space basis changes, though two---the Schmidt SSRE and the NMRE---depend on the tensor product structure of the flavour Hilbert space.
We take $N$ prime so the flavour space must have a trivial tensor product structure.

To understand the Schmidt SSRE, antiflatness, and NMRE, recall that the \textit{Schmidt decomposition} of any state $\ket \psi$ on a bipartite Hilbert space $\mathcal H \otimes \mathcal H$ is
\begin{align}\label{eq:schmidt-decomp}
\ket \psi = \sum s_\alpha \ket{u_\alpha} \otimes \ket{v_\alpha}\;,
\end{align}
where the $\{s_\alpha\}$ are the entanglement spectrum and $\ket{u_\alpha}$ and $\ket{v_\alpha}$ are separately orthonormal
\begin{align}
\begin{split}
\braket{u_\alpha|u_\beta} &= \delta_{\alpha\beta} \\
\braket{v_\alpha|v_\beta} &= \delta_{\alpha\beta}\;.
\end{split}
\end{align}
We work at leading order in perturbation theory, so the states we compute have less than the maximal Schmidt rank $N$ in general,
but in the full theory scattered states will have full rank with many perturbatively small Schmidt values $s_\alpha$.

The antiflatness~\cite{Tirrito:2023fnw} is
\begin{align}
  \mathcal F = \sum_\alpha s_\alpha^6 - \left(\sum_\alpha s_\alpha^4\right)^2\;.
\end{align}
In general the antiflatness is only a witness for nonlocal magic: it does not arise from minimizing a magic monotone under local unitaries, but any state with positive antiflatness must have non-zero non-local magic.
For a pure two-qubit state, however, antiflatness determines
the minimum of the second stabiliser \Renyi entropy over
local unitary transformations through the exact relation
$M_2^{\rm NL}=-\log(1-4\mathcal F)$~\cite{Qian:2025oit,Robin:2025dgw,Busoni:2026lvp}.

The Schmidt SSRE is another witness:
it is the second stabiliser \Renyi entropy 
\begin{align}
M_2(\ket{\psi}_s)
\end{align}
where $\ket{\psi}_s$ is the state in the Schmidt basis, i.e.
\begin{align}
  \ket{\psi}_s = \sum_\alpha s_\alpha \ket \alpha \otimes \ket{\alpha}
\end{align}
and $M_2(\cdot)$ is the second stabiliser \Renyi entropy (SSRE)
\begin{equation}
M_2(|\psi\rangle)=-\log\left[\frac1{N^2} \sum_{P} \big|\langle \psi|P|\psi\rangle\big|^4\right]\;.
\label{M2def}
\end{equation}
Because we work with qudits, the SSRE must be defined in terms of generalised Pauli operators \cite{veitchResourceTheoryStabilizer2014,Klich:2024iug}:
each $P$ above is a tensor product of onsite operators
\begin{align}
  T_{a_1a_2} = \begin{cases}
    i^{a_1a_2}Z^{a_1}X^{a_2} & N = 2\text{ (qubits) }\\
    \omega^{-\frac{a_1 a_2} 2} Z^{a_1} X^{a_2} & N \ge 3 \text{ (qudits) }
\end{cases}
\label{Pauligen}
\end{align}
  $a_1, a_2 \in \mathds Z_N$,
\begin{align}
  \omega = e^{2\pi i / N}\;,
\end{align}
and $Z$ and $X$ are the clock and shift operators
\begin{align}
\begin{split}
  Z &= \sum_a \omega^a \ket a \bra a, \\
  X &= \sum_a  \ket{a+1 \mod N}\bra{a},
\end{split}
\end{align}
where $\{|a\rangle\}_{a=0}^{N-1}$ is the fixed computational flavour basis. The SSRE is a magic monotone, at least for pure states~\cite{Leone:2024lfr,Turkeshi:2024pnj}; the Schmidt SSRE is conjectured to be the minimum of the SSRE over pure local basis changes~\cite{Busoni:2026lvp,Qian:2025oit}.

The NMRE is a bona fide measure of nonlocal magic: it is the distance of a quantum state $|\psi\rangle$ to the nearest stabiliser state, minimised over local unitary transformations on the two subsystems
\begin{align}
    D^{\rm NL}_{\min}(\psi) = \min_{U_A,U_B} \left[- \log F_{\rm stab}(U_A \otimes U_B \ket \psi)\right],
\end{align}
where 
\begin{equation}
    F_{\rm stab}(\psi)
    = \max_{C \in \mathcal{C}}
      |\langle 00 | C | \psi \rangle |^2 ,
\end{equation}
and $\mathcal{C}$ denotes the Clifford group on the two subsystems.
When each subsystem has a tensor product decomposition $\mathcal H = (\mathds C^N)^{\otimes \nu}$, $N$ prime, 
the NMRE has been shown to be
\begin{align}
    D^{\rm NL}_{\min}(|\psi\rangle) = - \log\left[\max_{0 \le k \le \nu,\ k \in \mathds Z} \frac 1 {N^k} \left(\sum_{i = 1}^{N^k} s_i\right)^2\right]\;;
    \label{DNLres}
\end{align}
in our case---of a single $N$-dimensional qudit in each subsystem---the maximization is over $k = \{0,1\}$ and the NMRE reduces to 
\begin{align}
    D^{\rm NL}_{\min}(|\psi\rangle) = - \log\left[\max\left(s_1^2, N^{-1} \left[\sum_{\alpha=1}^N s_{\alpha}\right]^2\right)\right]\;.
\end{align}

\section{Scalar theory with a single random scattering process}\label{s:single-scattering}
\label{sec:scalars}

\subsection{Scattering in flavour space}
\label{sec:flavour}
 Rather than deal with the full complication of a general tensor coupling, we will first consider the simpler case 
\begin{equation}
    \Lambda_{ijkl} = 2(\lambda\delta_{ik}\delta_{jl} + \kappa H_{ik}H_{jl}) + (i \leftrightarrow j),
    \label{lambdaH}
\end{equation}
such that eq.~(\ref{Ldef}) reduces to 
\begin{equation}
    {\cal L}_{\bf H}=\partial_\mu \phi^\dag_i \partial^\mu \phi_i -m^2 \phi^\dag_i\phi_i-\lambda (\phi^\dag_i \phi_i)^2
    -\kappa(\phi^\dag_i H_{ij} \phi_j)^2
    \label{LHdef}
\end{equation}
with implied sums on repeated indices. The coupling $\lambda$ multiplies the flavour-singlet, or traceful, contribution, while $\kappa$ controls the flavour-dependent traceless contribution encoded by the matrix ${\bf H}$. We will further assume that ${\bf H}$ is valued in the Lie algebra of $\mathrm{SU}(N)$, with generators $\{{\bf T}^a\}$:
\begin{equation}
{\bf H}=h_a{\bf T}^a,\quad  {\bf H}^\dag={\bf H},\quad
{\rm Tr}({\bf H})=0,\quad {\rm Tr}[{\bf T}^a{\bf T}^b]=\frac12 \delta^{ab}.
\label{Hdef}
\end{equation}
Then, a suitable SU(N)-invariant measure for an ensemble of theories labelled by coupling matrices ${\bf H}$ is\footnote{This construction is not completely general: it does not give any terms of the form $(\phi^\dagger \mathbf H \phi) (\phi^\dagger \phi)$, which would occur as cross-terms if we allowed $\mathbf H$ to have a trace part.}
\begin{equation}
d\mu({\bf H})=\frac{1}{{\cal N}}\exp\left[
-\frac{{\rm Tr}({\bf H}^2)}{\sigma^2}\right]\prod_{a=1}^{N^2-1}dh_a.
\label{measure}
\end{equation}

Let us now consider the $2\rightarrow 2$ scattering process 
\begin{equation}
\phi_i(p_1)+\phi_j(p_2)\rightarrow \phi_k(p_3)+\phi_l(p_4),
\end{equation}
depicted in fig.~\ref{fig:scatter}. Here, two scalar particles with flavours $i$ and $j$ scatter, producing particles of flavours $k$ and $l$ in the final state. At leading order in perturbative QFT, the particles interact via a contact interaction, whose Feynman rule is straightforwardly obtained from eq.~(\ref{LHdef}) by differentiating with respect to the external fields. The resulting scattering amplitude is
\begin{equation}
{\cal M}_{ij\rightarrow kl}=-2[\lambda(\delta_{ki}\delta_{lj}
+\delta_{kj}\delta_{li})+\kappa(H_{ki}H_{lj}
+H_{kj}H_{li})].
\label{amp}
\end{equation}
With degenerate scalar masses, the on-shell kinematics and
external-state normalisation factors are independent of the flavour
labels. Moreover, the tree-level contact amplitude in
eq.~(\ref{amp}) is independent of momentum. At fixed incoming and
outgoing momenta, the common kinematic factors therefore cancel
when normalising the flavour state. We choose the outgoing momentum
configuration to differ from the unscattered configuration, so that
the identity contribution to the S-matrix does not contribute.

For an incoming flavour state $|\psi_{\mathrm{in}}\rangle$, the
normalised conditional outgoing flavour state is
\[
|\psi_{\mathrm{out}}\rangle
=
\frac{\mathcal M_{\mathbf H}|\psi_{\mathrm{in}}\rangle}
{\|\mathcal M_{\mathbf H}|\psi_{\mathrm{in}}\rangle\|},
\]
where
$\langle kl|\mathcal M_{\mathbf H}|ij\rangle
=\mathcal M_{ij\to kl}$.

One may now take given initial states, and examine what various quantum information measures look like for the final state. Arguably the simplest example to start with is the explicit case of $N=2$, such that the incoming and outgoing scalars are qubits in flavour space. Let us also take the incoming flavour state to be the computational basis state $|00\rangle$. The amplitude of eq.~(\ref{amp}) then produces the outgoing state
\begin{equation}
|\psi_{\bf H}\rangle=\frac{\lambda|00\rangle+\kappa({\bf H}|0\rangle\otimes {\bf H}|0\rangle)}{\sqrt{q_{\bf H}}},
\label{psiH}
\end{equation}
where we have defined the normalisation factor
\begin{equation}
q_{\bf H}=\lambda^2+2\lambda\kappa H_{00}^2+\kappa^2[\langle 0|{\bf H}^2|0\rangle]^2.
\label{qHdef}
\end{equation}

\subsection{Quantum Information measures}
\label{sec:QI}

The QI measures introduced above can be written in terms of the eigenvalues of the reduced density matrix for one of the qubits, which we take to be the first. To solve for this, let us first write the coupling matrix as
\begin{equation}
    {\bf H}=\frac12\left(\begin{array}{cc}
        h_3 & h_1-ih_2 \\ h_1+ih_2 & -h_3
    \end{array}\right)=\left(\begin{array}{cc}
        a & b^* \\ b & -a
    \end{array}\right),
    \label{Hform}
\end{equation}
so that the state of eq.~(\ref{psiH}) becomes
\begin{equation}
|\psi_{\bf H}\rangle=\frac{\left[
(\lambda+\kappa a^2)|00\rangle + \kappa a b \left(
|01\rangle+|10\rangle
\right)+\kappa b^2|11\rangle
\right]}{\sqrt{q_{\bf H}}},
\label{psiH2}
\end{equation}
with
\begin{equation}
q_{\bf H}=\lambda^2+2\lambda\kappa a^2+\kappa^2(a^2+|b|^2)^2.
\label{qH2}
\end{equation}  
The coefficients may be collected into the matrix
\begin{equation}
{\bf A}_{\bf H}=\frac{1}{\sqrt{q_{\bf H}}}\left(\begin{array}{cc}
\lambda+\kappa a^2 & \kappa a b \\ \kappa a b & \kappa b^2
\end{array}\right),
\label{AHdef}
\end{equation}
so that the reduced density matrix for the first qubit $A$ is 
\begin{equation}
    \rho_A={\bf A}_\mathbf{H} {\bf A}^\dag_{\mathbf{H}}.
    \label{rhoAdef}
\end{equation}
The eigenvalues $r_\pm$ of $\rho_A$ can be found from the characteristic equation
\begin{equation}
r_{\pm}^2-r_\pm {\rm Tr}[\rho_A]+{\rm det}[\rho_A]=0.
\label{characteristic}
\end{equation}
Using the fact that ${\rm Tr}[\rho_A]=1$, one finds
\begin{equation}
    r_{\pm}=\frac{1\pm\sqrt{1-C_H^2}}{2},
    \label{rpmdef}
\end{equation}
where
\begin{equation}
C_H=2\sqrt{{\rm det}[\rho_A]}=2|{\rm det}[{\bf A}_{\bf H}]|=
\frac{2|\kappa\lambda| |b|^2}{q_{\bf H}}.
\label{CHdef}
\end{equation}  
This vanishes for $b=0$, corresponding to the fact (from eq.~(\ref{psiH2})) that the coupling does not change the incoming state in that case. From the eigenvalues of eq.~(\ref{rpmdef}), one may rotate the final state from the computational basis to the {\it Schmidt basis}, defined such that the coefficient matrix is diagonalised:
\begin{equation}
|\psi_{\bf H}\rangle_s=s_+|00\rangle_s+s_-|11\rangle_s,\quad
s_\pm=\sqrt{r_{\pm}}.
\label{spm}
\end{equation}
Throughout the following, we will be particularly interested in the magic of final states, for which a number of measures prove to be useful.

First consider the Schmidt SSRE and the antiflatness.
The Schmidt SSRE depends on the Pauli string expectation values in the Schmidt basis;
the only non-zero Pauli string expectation values are
\begin{align}
\langle II\rangle&=\langle ZZ\rangle=1;\\
\langle ZI\rangle&=\langle IZ\rangle=r_+-r_-=\sqrt{1-C_H^2};\\
\langle XX\rangle&=-\langle YY\rangle=C_H.
\label{Pvals}
\end{align}
Thus, the sum over Pauli strings becomes
\begin{equation}
\frac14\sum_P \langle P\rangle^4=\frac14\left[
2+2(1-C_H^2)^2+2C_H^4
\right]
\label{M2arg}
\end{equation}
and one has~\cite{Qian:2025oit,Busoni:2026lvp}
\begin{equation}
M_2(|\psi\rangle_s)=
-\log(1-C_H^2+C_H^4).
\label{M2schmidt}
\end{equation}
Recall that the antiflatness is
\begin{equation}
\label{antiflatness}
\begin{aligned}
{\cal F}&={\rm Tr}[\rho_A^3]-\left({\rm Tr}[\rho_A^2]\right)^2\\
&=r_+^3+r_-^3-(r_+^2+r_-^2)^2,
\end{aligned}
\end{equation}
where we have written this explicitly in terms of the eigenvalues of the reduced density matrix in the second line. One then finds
\begin{equation}
{\cal F}=\frac{C_H^2(1-C_H^2)}{4}.
    \label{Fres}
\end{equation}
For two qubits, it is known that the antiflatness is directly related to the non-local SSRE, i.e.\ the SSRE minimised over all local unitary transformations of each individual qubit~\cite{Qian:2025oit,Robin:2025dgw,Busoni:2026lvp}.

For a two-dimensional flavour process and the single scattering interaction we consider in this section,
the non-local minimum relative entropy of non-stabiliserness (NMRE) takes the form
\begin{align}
    D^{\rm NL}_{\min}(|\psi\rangle) &= - \log\max\left[s_+^2, (s_+ + s_-)^2/2 \right]\;;
\end{align}
using eqs.~(\ref{rpmdef}, \ref{spm}) one then finds
\begin{equation}
\begin{aligned}
D^{\rm NL}_{\min}(|\psi\rangle_s)
  &= -\log\left(\frac{1+x_H}{2}\right),\\
x_H &=
\begin{cases}
\sqrt{1-C_H^2}, & 0 \le C_H \le 1/\sqrt{2},\\
C_H,            & 1/\sqrt{2} < C_H \le 1.
\end{cases}
\end{aligned}
\label{DLresult}
\end{equation}
Equations~(\ref{M2schmidt}, \ref{Fres}, \ref{DLresult}) exemplify the well-known fact that, for two-qubit scattering, various quantum information measures can all be ultimately related to a single common quantity, which in this case we have chosen to be $C_H$ of eq.~(\ref{CHdef}).

\section{Magic principles from the ensemble distribution}
\label{sec:averages}

Having established that all QI measures of interest are given in terms of $C_H$ for rank-two states%
\footnote{
This is the case, for example, when the flavour space has dimension $N = 2$, or when $N >2$ but $R = 1$ and the input state is a tensor product.
}
let us now see how to calculate the average of any such measure over the ensemble of theories defined by the measure of eq.~(\ref{measure}). We may first use eq.~(\ref{Hdef}) to write
\begin{equation}
{\rm Tr}[{\bf H}^2]=\frac12 (h_1^2+h_2^2+h_3^2),
\label{TrH2}
\end{equation}  
such that eq.~(\ref{measure}) becomes
\begin{equation}
d\mu=\frac{1}{(2\pi\sigma^2)^{3/2}}e^{-(h_1^2+h_2^2+h_3^2)/(2\sigma^2)}
dh_1\, dh_2\, dh_3,
\label{measurecalc1}
\end{equation}  
where the appropriate normalisation factor ${\cal N}=(2\pi\sigma^2)^{3/2}$ ensures that the distribution integrates to one. One may now switch to the spherical polar coordinates in the space of components $\{h_a\}$:
\begin{equation}
    h_1=r\sin\theta\cos\phi,\quad h_2=r\sin\theta\sin\phi,\quad
    h_3=r\cos\theta,
    \label{hspherical}
\end{equation}
such that eqs.~(\ref{Hform}, \ref{qH2}, \ref{CHdef}) yield
\begin{equation}
C_H=\frac{8\kappa\lambda r^2\sin^2\theta}{16\lambda^2+8\kappa\lambda r^2\cos^2\theta+\kappa^2 r^4}.
\label{CHspherical}
\end{equation}
The measure itself becomes
\begin{equation}
d\mu = \frac{r^2 \sin\theta}{(2\pi\sigma^2)^{3/2}}
       e^{-r^2/(2\sigma^2)}\,dr\,d\theta\,d\phi ,
\label{measurecalc2}
\end{equation}
and the fact that $C_H$ is independent of $\phi$ means that the $\phi$ integral can be carried out immediately. For the $\theta$ integral, we may use the fact that any function of $C_H$ is (from eq.~(\ref{CHspherical})) even in $\cos\theta$. This motivates transforming to the variable 
\begin{equation}
u=|\cos\theta|.
\label{udef}
\end{equation}  
Also, it is convenient to define the transformed radial variable $\eta$ via
\begin{equation}
r=\sqrt{\frac{4\lambda}{\kappa}}\eta^{1/2}.
\label{etadef}
\end{equation}
Applying eqs.~(\ref{udef}, \ref{etadef}) to eq.~(\ref{measurecalc2}), one finds that the ensemble average of any function $f(C_H)$ assumes the form
\begin{equation}
\label{fCHav}
\begin{aligned}
\langle f(C_H) \rangle &=\frac{1}{\beta^{3/2} \Gamma(3/2)}\int_0^\infty d\eta \,\eta^{1/2} e^{-\eta/\beta}\int_0^1 du \\
&\quad \times f\left(
\frac{2\eta(1-u^2)}{1+2\eta u^2+\eta^2}
\right),
\end{aligned}
\end{equation}
where all dependence on the couplings is now in the parameter
\begin{equation}
\beta=\frac{\kappa \sigma^2}{2\lambda}.
\label{betadef}
\end{equation}
From eq.~(\ref{fCHav}), we see that the original Gaussian distribution of the variables $h_a$ translates into two different probability distributions for the alternative coordinates $\eta$ and $u$. The latter is uniformly distributed in the interval $[0,1]$, whereas the former follows the Gamma distribution: $\eta \sim \Gamma(3/2,1/\beta)$.

\begin{figure*}[t]
    \centering
    \subfloat[]{\includegraphics[width=\columnwidth]{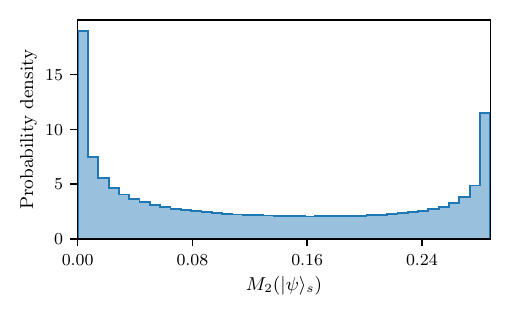}}\hfill
    \subfloat[]{\includegraphics[width=\columnwidth]{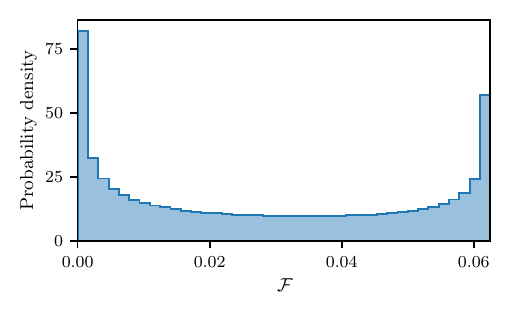}}\\
    \subfloat[]{\includegraphics[width=\columnwidth]{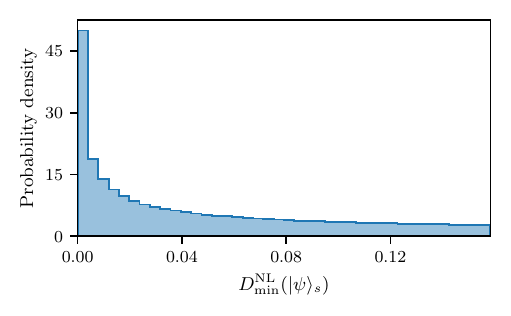}}
    \caption{Histograms showing the distribution of QI measures in the final state of two-qubit scattering in the ensemble of theories of eqs.~(\ref{LHdef}, \ref{measure}): (a) second stabiliser R\'{e}nyi entropy in the Schmidt basis; (b) antiflatness; (c) non-local minimum relative entropy of non-stabiliserness. The blue histograms are obtained by Monte Carlo sampling (with 2M theories), for $\beta=0.5$ as defined in eq.~(\ref{betadef}).
    }
    \label{fig:histograms}
\end{figure*}

Armed with these results, one may calculate the ensemble distribution of the Schmidt basis SSRE, antiflatness, and NMRE of eqs.~(\ref{M2schmidt}, \ref{Fres}, \ref{DLresult}) respectively. Results are shown in figure~\ref{fig:histograms}, and reveal a wide distribution for both the Schmidt basis SSRE, and antiflatness, with peaks at both high and low values, where the highest possible value saturates a known upper bound~\cite{Qian:2025oit} for the Schmidt basis SSRE of $\log(4/3)\simeq 0.288$. Interestingly, this implies that either maximising or minimising the magic / antiflatness produced in the final state picks out a region of high probability in the Gaussian ensemble of theories. This provides an explanation for the emergence of maximisation or minimisation of magic, at least for the family of toy models considered here, with an underlying Gaussian measure. The ensemble means for each quantity are found to be:
\begin{equation}
    \label{QIaverages}
    \begin{aligned}
        \langle M_2(|\psi\rangle_s)\rangle &= 0.127, \\
        \langle {\cal F}\rangle &= 0.0287, \\
        \langle D^{\rm NL}_{\min}(|\psi\rangle_s)\rangle &= 0.0474.
    \end{aligned}
\end{equation}
These represent the average magic (according to our different definitions) in the final state, and we see that each measure is indeed non-zero.

The average magic of eq.~(\ref{QIaverages}) is far from the typical magic:
indeed the Schmidt SSRE (a) and the antiflatness (b) are strongly bimodal near their upper and lower bounds,
while the NMRE (c) is broadly distributed with a peak at its lower bound $D^{\mathrm{NL}}_{\min} = 0$.
The peaks come from the fact that the entanglement spectrum, hence the nonlocal magic, is parametrised by a single variable $C_H$.
To understand this, write $\mathcal M$ for the map from $C_H$ to some measure of magic%
---whether the Schmidt SSRE, the antiflatness, or the NMRE.
The probability distribution of the magic measure is then
\begin{align}
p(M) = \sum_{C_H \in \mathcal M^{-1}(M)}\left|\frac {d \mathcal M}{dC_H}\right|^{-1} p(C_H)\;,
\end{align}
where the sum arises from the fact that the map from $C_H$ to ${\cal M}$ may be many-to-one. 
If $\mathcal M$ is differentiable near an extremum, $\frac{d {\mathcal M}}{dC_H}$ approaches zero, giving a singularity at the extremum. This type of mechanism has been discussed previously in e.g. ref.~\cite{Iannotti:2025ykc}, and we note that its general nature will be relatively insensitive to the underlying probability distribution for the Lagrangian parameters.

It is now interesting to compare these results with the magic of the average final state i.e. such that the averaging is performed {\it before} quantifying the magic. To obtain the latter, we may note that the density matrix associated with the final state of eq.~(\ref{psiH}) is
\begin{equation}
\rho_{\bf H} = \frac{tt^\dagger}{q_{\bf H}},\quad t = (\lambda + \kappa a^2, \kappa a b, \kappa a b, \kappa b^2)^{T},
\end{equation}
expressed in the basis $(|00\rangle, |01\rangle, |10\rangle, |11\rangle)$. Upon using eqs.~(\ref{Hform}, \ref{hspherical}), any component with a residual dependence on $b$ or $b^*$ (other than through $|b|^2$) will contain explicit factors of $e^{\pm i\phi}$ or $e^{\pm 2i\phi}$. Such components vanish when performing the $\phi$ integral in eq.~(\ref{measurecalc2}), due to independence of $\phi$ of the rest of the integrand. Making the further transformations of eqs.~(\ref{udef}, \ref{etadef}), one finds that the ensemble-averaged final state density matrix has the form
\begin{equation}
    \langle \rho_{\bf H}\rangle=\alpha_{00} |00\rangle\langle 00 |
    +\alpha_{++}|\Psi_+\rangle\langle \Psi_+|+\alpha_{11}|11\rangle
    \langle 11|.
    \label{rhoHav}
\end{equation}
We have here introduced the maximally entangled state
\begin{equation}
|\Psi_{+}\rangle=\frac{1}{\sqrt{2}}\left(|01\rangle+|10\rangle\right),
\label{Psi+}
\end{equation}
as well as the coefficients
\begin{equation}
    \alpha_{ij}=\frac{1}{\beta^{3/2}}\frac{1}{\Gamma(3/2)}
    \int_0^\infty d\eta \, \eta^{1/2} e^{-\eta/\beta}\int_0^1 du
    \,\xi_{ij}(\eta,u),
    \label{alphaij}
\end{equation}
defined in terms of the corresponding integrands
\begin{equation}
\label{xiij}
\begin{aligned}
(\xi_{00},\xi_{++},\xi_{11})=
&\left(\frac{(1+u^2\eta)^2}{1+2u^2\eta+\eta^2},
\frac{2u^2(1-u^2)\eta^2}{1+2u^2\eta+\eta^2},\right.\\
&\left.\quad \frac{(1-u^2)^2\eta^2}{1+2u^2\eta+\eta^2}\right).
\end{aligned}  
\end{equation}
It is ambiguous how to talk about the magic of the ensemble-averaged final state, given that this is now a mixed state (i.e.\ a statistical mixture of pure states). As stressed in ref.~\cite{Viscardi:2026oos}, one way to proceed is to consider the so-called {\it magic of formation}
\begin{equation}
{\cal M}_f(\rho)=\inf_{\{p_i,\phi_i\}}\left[
\sum_i p_i {\cal M}(\phi_i): \rho=\sum_i p_i\phi_i
\right].
\label{Mfdef}
\end{equation}
Here, one takes the infimum (greatest lower bound) of the magic over all possible decompositions $\{p_i,\phi_i\}$ consistent with a given density matrix $\rho$, where one's chosen magic measure acts separately on each partial density matrix $\phi_i$ in the decomposition. It is straightforward to show that this quantity vanishes for the ensemble-averaged state of eq.~(\ref{rhoHav}). First, one notes that the two-qubit states $|00\rangle$, $|\Psi_+\rangle$ and $|11\rangle$ are all stabiliser, so that the magic of each vanishes. This in turn implies ${\cal M}_f\leq 0$. However, the fact that magic cannot be negative implies that ${\cal M}\geq 0$, such that the greatest lower bound must then be ${\cal M}_f=0$, as claimed. We therefore see that the magic of the average final state does not in fact act as a measure of the typical magic of a final state picked at random from the ensemble.

\subsection{Extension to qudits}
\label{sec:qudits}

It is straightforward to extend the above calculations to general qudits in flavour space ($N>2$). Defining 
\begin{equation}
H_{00}=a,\quad H_{i0}=b_i,\quad H_{0i}=b_i^*,\quad i=1,\ldots, N-1,
\label{H00def}
\end{equation}
the state of eq.~(\ref{psiH}) may be written as
\begin{equation}
\begin{aligned}
    |\psi_H\rangle=\frac{1}{\sqrt{q_{\bf H}}}
    \Big[(\lambda+\kappa a^2)|00\rangle+ &\kappa a |\vec{b}|
    (|0u\rangle+|u0\rangle)\\
    +&\kappa |\vec{b}|^2|uu\rangle
    \Big], 
    \label{psiHN}
\end{aligned}
\end{equation}
where we have defined the normalised state
\begin{equation}
|u\rangle=\frac{b_i}{|\vec{b}|}|i\rangle,
\label{ustate}
\end{equation}
and the normalisation parameter is now given by
\begin{equation}
q_{\bf H}=(\lambda+\kappa a^2)^2+2\kappa^2 a^2|\vec{b}|^2
+\kappa^2|\vec{b}|^4.
\label{qHdef2}
\end{equation}
This state has Schmidt rank 2, because $R = 1$ and the initial state was a tensor product state.
The $b_j$, $j \ne 0$, are i.i.d. from the complex Gaussian with variance $\sigma^2$, so for large $N$
\begin{align}
\begin{split}
\|b\|^2 &= \sum_j |b_j|^2 \sim N \sigma^2 \\
\|b\|^4 &= \sum_{jl} |b_j|^2 |b_{l}|^2 \sim N^2 \sigma^4\;.
\end{split}
\end{align}
(where in each case we only consider the leading-order-in-$N$ terms).
So
\begin{align}
q_{\bf H} \approx (\lambda+\kappa a^2)^2+2\kappa^2 a^2 \sigma^2 N +\kappa^2N^2\sigma^4\;.
\end{align}

The scaling of $q_{\mathbf H}$ constrains how $\kappa$ must scale with $N$ in order for our perturbative assumption to be physical in the large-$N$ limit.
For the scattering to be perturbative, we need $q_{\mathbf H}\lesssim 1$ 
and consequently
\begin{align}
\kappa \ll (N\sigma^2)^{-1} \lesssim 1\;.
\end{align}
It will therefore sometimes be convenient to parametrise
\begin{align}
\kappa = \tilde \kappa/N
\end{align}
for some $\tilde \kappa$ which we can keep constant as we take $N$ large.

\begin{figure*}[t]
    \centering
    \subfloat[]{\includegraphics[width=\columnwidth]{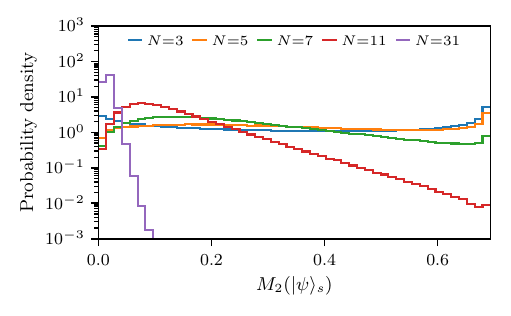}}\hfill
    \subfloat[]{\includegraphics[width=\columnwidth]{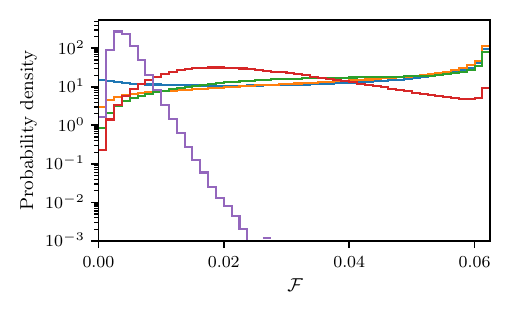}}\\
    \subfloat[]{\includegraphics[width=\columnwidth]{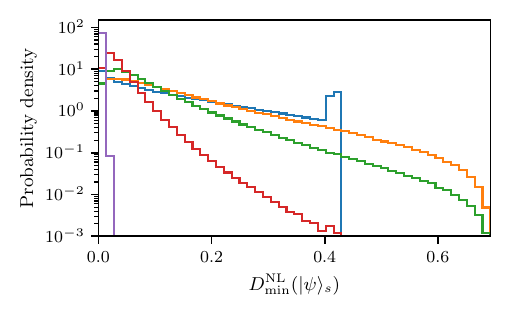}}
    \caption{Histograms showing the distribution of QI measures in the final state of two-qudit scattering in the ensemble of theories of eqs.~(\ref{LHdef}, \ref{measure}): (a) second stabiliser R\'{e}nyi entropy in the Schmidt basis; (b) antiflatness; (c) non-local minimum relative entropy of non-stabiliserness. Histograms are obtained by Monte Carlo sampling (with 2M theories), for different values of the number of qudit states $N$, and for $\beta=0.5$ as defined in eq.~(\ref{betadef}).
    }
    \label{fig:histogramsN}
\end{figure*}

Comparison with eq.~(\ref{psiH2}) shows that, with the single interaction matrix ${\bf H}$ that appears in the model of eq.~(\ref{LHdef}), the final state remains of rank 2, and where the state $|1\rangle$ in the two-qubit case is replaced by the state $|u\rangle$. One may  calculate the QI measures of eqs.~(\ref{M2schmidt}, \ref{Fres}, \ref{DLresult}), subject to a number of differences. Firstly, eq.~(\ref{CHdef}) is replaced by
\begin{equation}
C_H=\frac{2\kappa\lambda|\vec{b}|^2}{q_{\rm H}}.
\label{CHdef2}
\end{equation}
That is, the single parameter $b$ appearing in eq.~(\ref{Hform}) is replaced by the magnitude of the $N$-dimensional vector with components $b_i=H_{i0}$. Secondly, the Schmidt basis SSRE must utilise the generalised Pauli operators introduced in eqs.~(\ref{Pauligen}), and the result turns out to be
\begin{equation}
M_2(|\psi\rangle_s)=\begin{cases}
    -\log(1-C_H^2+C_H^4),\quad N=2;\\
    -\log(1-C_H^2+C_H^4/2),\quad N>2.
\end{cases}
\label{M2SchN}
\end{equation}
(The $N > 2$ Schmidt SSRE only takes this form when the state has Schmidt rank $2$; that is the case here since we consider $R = 1$).
For $N>2$, this reaches a maximum at $\log(2)\simeq 0.693$, rather than $\log(4/3)\simeq 0.288$ as in the qubit case. Furthermore, carrying out similar steps to the derivation of eq.~(\ref{DLresult}), and using the fact that the maximum possible Schmidt rank for $N$-dimensional qudits is $N$, one finds that the NMRE is given by 
\begin{equation}
D_{\rm min}^{\rm NL}(|\psi\rangle) = -\log{\rm max}
\left\{\frac{1+\sqrt{1-C_H^2}}{2},
\frac{1+C_H}{N}\right\}.
\label{DLresultN}
\end{equation}
The form of the antiflatness in terms of $C_H$, given in eq.~(\ref{Fres}), is unchanged. Another source of $N$-dependence shows up in generalising the probability distribution used for obtaining ensemble averages. To this end, one may parametrise the $N\times N$ matrix ${\bf H}$ as follows:
\begin{equation}
    {\bf H}=\left(\begin{array}{cc} a & \vec{b}^\dag \\
    \vec{b} & {\bf K}-\frac{a}{N-1}{\bf I}_{N-1}\end{array}\right).
    \label{Hparam}
\end{equation}
Here $a=H_{00}\in{\mathbb R}$ and $b_i=H_{i0}$ have already been introduced, ${\bf I}_{N-1}$ is a $(N-1)$-dimensional identity matrix, and ${\bf K}$ is a traceless Hermitian matrix, where the latter properties follow directly from eq.~(\ref{Hdef}). A direct computation gives
\begin{equation}
{\rm Tr}({\bf H}^2)=\frac{N}{N-1}a^2+2\vec{b}^\dag \vec{b}
+{\rm Tr}({\bf K}^2),
\label{TrH2N}
\end{equation}
such that the measure of eq.~(\ref{measure}) becomes\footnote{The transformation from the generator coefficients $\{h_a\}$ in eq.~(\ref{measure}) to the variables of eq.~(\ref{measureN}) is linear, so that the Jacobian can be absorbed into the overall normalisation constant.}
\begin{equation}
\begin{aligned}
    d\mu({\bf H})&\propto e^{-Na^2/[(N-1)\sigma^2]}da\\
    &\quad\times \prod_{i=1}^{N-1}e^{-2|b_i|^2/\sigma^2}
    d{\rm Re}(b_i)d{\rm Im}(b_i)\\
    &\quad \times e^{-{\rm Tr}({\bf K}^2)/\sigma^2}d{\bf K}.
    \end{aligned}
    \label{measureN}
\end{equation}
Functions of the parameter $C_H$ of eq.~(\ref{CHdef2}) are independent of the matrix components of ${\bf K}$. Thus, the integral over the latter may be performed in eq.~(\ref{measureN}), leading to an overall normalisation constant. For the $\{b_i\}$ integrals, one may write
\begin{equation}
    b_i=\sqrt{z_i}e^{i\varphi_i},
    \label{biparam}
\end{equation}
such that
\begin{equation}
d{\rm Re}(b_i)d{\rm Im}(b_i)=\frac12 dz_i d\varphi_i.
\label{dRebi}
\end{equation}
One may then carry out the $\{\varphi_i\}$ integrals to again give an overall constant factor, given that eq.~(\ref{CHdef2}) depends only on $|\vec{b}|$. One is left with the collection of integrals
\begin{align}
\prod_{i=1}^{N-1}\int_0^\infty& dz_i e^{-2z_i/\sigma^2}
=\int_0^\infty d|\vec{b}|^2 \delta\left(|\vec{b}|^2-\sum_{i=1}^{N-1}z_i
\right)\notag\\
&\quad\times e^{-2|\vec{b}|^2/\sigma^2} \left(\prod_{i=1}^{N-1}\int_0^\infty dz_i\right)\notag\\
&=\frac{1}{\Gamma(N-1)}\int_0^\infty d|\vec{b}|^2 |\vec{b}|^{2N-4}
e^{-2|\vec{b}|^2/\sigma^2}
\label{ziint}
\end{align}
At this stage, the invariant measure acting on integrands depending only on $C_H$ takes the form
\begin{align}
&\int d\mu({\bf H})=\frac{1}{\Gamma(N-1)}\sqrt{\frac{N}{\pi\sigma^2(N-1)}}
\left(\frac{2}{\sigma^2}\right)^{N-1}\notag\\
&\times\int_{-\infty}^\infty da
\int_{0}^\infty d|\vec{b}|^2\, |\vec{b}|^{2N-4}
\exp\left[-\frac{Na^2}{\sigma^2(N-1)}-\frac{2|\vec{b}|^2}{\sigma^2}\right]
,
\label{measureN2}
\end{align}
where we have instated the correct normalisation factor. To make contact with the $N=2$ case, we may transform further to the variables $(\eta,u)$ defined via
\begin{equation}
a^2=\frac{\lambda\eta u^2}{\kappa},\quad |\vec{b}|^2=\frac{\lambda\eta}
{\kappa}(1-u^2),
\label{uetadef2}
\end{equation}  
with Jacobian
\begin{equation}
J=\frac{2\lambda^2}{\kappa^2}\eta u.
\label{Jdef}
\end{equation}
After some algebra, one finds that ensemble averages of functions $f(C_H)$ for general $N$ are given by
\begin{equation}
\label{fCHN}
\begin{aligned}
&\langle f(C_H)\rangle =
  \frac{2}{\sqrt{\pi}\,\Gamma(N-1)\,\beta^{N-1/2}}
  \sqrt{\frac{N}{2(N-1)}}
\\
&\quad\times
  \int_0^\infty d\eta\int_0^1 du\,
  \eta^{N-3/2}(1-u^2)^{N-2}
\\
&\quad\times
  \exp\!\left[
    -\frac{\eta}{\beta}
    \left(1-\frac{(N-2)u^2}{2(N-1)}\right)
  \right]
\\
&\quad\times
  f\!\left(
    \frac{2\eta(1-u^2)}{1+2\eta u^2+\eta^2}
  \right).
\end{aligned}
\end{equation}
with $\beta=\kappa \sigma^2/(2\lambda)$, as before.
This reduces to eq.~(\ref{fCHav}) in the case $N=2$, whence the probability distribution factorises into two independent distributions for $\eta$ and $u$. For $N>2$, the joint probability density in eq.~\eqref{fCHN}
does not factorise, which does not pose a problem for
numerical evaluation. In figure~\ref{fig:histogramsN}, we present results for the three QI measures of eqs.~(\ref{M2SchN}, \ref{Fres}, \ref{DLresultN}), obtained using Monte Carlo sampling from the joint probability distribution of eq.~(\ref{fCHN}). Results are shown for different prime qudit dimensions $N$, and one sees that the overall behaviour is qualitatively different as $N$ increases. For low values of $N$, the antiflatness and magic profiles are similar to the $N=2$ results of fig.~\ref{fig:histograms}. In particular, both low and high values of the measures are associated with high probability, so that minimising or maximising magic is natural. As $N$ increases, on the other hand, the region of high probability at high values of each QI measure disappears, leaving only the region associated with low values. This can be understood as follows. The Gaussian probability distribution for $a$ and $b_i$ of eq.~(\ref{measureN}) implies the ensemble expectation values
\begin{equation}
\langle a^2\rangle=\frac{\sigma^2(N-1)}{2N},\quad
\langle |\vec{b}|^2\rangle=\frac{\sigma^2(N-1)}{2},
\label{abexp}
\end{equation}
from which one sees that the typical value of $|\vec{b}|^2$ dominates over $a^2$ as $N$ becomes large. The general final state of eq.~(\ref{psiHN}) is then dominated by its final term, so that it becomes approximately proportional to the product state $|uu\rangle$. This then leads to low values of magic at high $N$ and fixed couplings ($\beta$), as is indeed observed in fig.~\ref{fig:histogramsN}.

A further notable feature in fig.~\ref{fig:histogramsN} is the behaviour of the NMRE for $N=3$. Whilst the distribution of ${\rm D}_{\rm min}^{\rm NL}(|\psi\rangle_s)$ smoothly decays for higher qudit dimension $N$, the $N=3$ result shows a sharp cutoff at moderate values, preceded by an enhancement. This can be understood directly from eq.~(\ref{DLresultN}) as follows. By evaluating the maximum explicitly as a function of $C_H$, one finds
\begin{equation}
D^{\rm NL}_{\rm min}(C_H)\Big|_{N=3}=
\begin{cases}
-\log\left(\frac{1+\sqrt{1-C_H^2}}{2}\right),\ 0\leq C_H\leq C_*\\
\log\left(\frac{3}{1+C_H}\right),\ C_*\leq C_H\leq 1
\end{cases}
\label{DLresultN2}
\end{equation}   
where
\begin{equation}
C_*=\frac{2+6\sqrt{3}}{13}\simeq 0.953.
\label{Cstar}
\end{equation}
Whilst $C_H$ increases from zero to $C_*$, the NMRE also increases, reaching a maximum at
\begin{equation}
    {\rm max}\left[D^{\rm NL}_{\rm min}(C_H)\Big|_{N=3}\right]=
    \log(5-2\sqrt{3})\simeq 0.429.
    \label{DLmax}
\end{equation}
Then, as $C_H$ increases further from $C_*$ to one, the NMRE decreases again, reaching a value of $\log(3/2)\simeq 0.405$ at $C_H=1$. Thus, the distribution for the NMRE is cut-off at 0.429, and sees an enhancement due to receiving contributions from both branches in eq.~(\ref{DLresultN}) for $0.405\leq D_{\rm min}^{\rm NL}(|\psi\rangle_s)\leq 0.429$. This is the feature that is clearly seen in fig.~\ref{fig:histogramsN}. For prime values of $N\geq 5$, one may verify that only a single branch of the NMRE contributes when taking the maximum, leading instead to a smooth decay of the distribution, as observed in the figure.

The qudit nonlocal magic measures of fig.~\ref{fig:histogramsN} do not show the minimum-magic peaks seen in the qubit case (fig.~\ref{fig:histograms}), though they do show peaks at the maximum Schmidt SSRE and antiflatness.
The minimum magic peak does not appear because the maximally entangled qudit stabiliser states are not accessible at $R = 1$.
To understand this, first note that there are two classes of two-qudit stabiliser states:
tensor product states---in our case this must be $\ket{00}$, since the $\lambda$ scattering already forces the output to have some amplitude on that state---and maximally entangled states, i.e. states with flat Schmidt spectrum $\frac 1 {\sqrt{3}} [1,1,1]$.
In both the qubit case and the $N > 2$ qudit case, the region around the tensor product state has small measure---the tensor product state itself is the $\|\vec b\| = 0$.
In the qubit case the maximally entangled states result from an extended set at some nonzero $\|\ket b\|$.
But in the qudit case, because $R = 1$ and our input state is a tensor product state, the output state has rank 2:
the maximally entangled state is not a possible output of this scattering process.
The region around it, which could give rise to a peak, is therefore not accessible.
In general, the existence of peaks will depend on the flavour space dimension $N$, the number of interactions $R$, and the Schmidt rank of the input state.

To summarise, in this section we have considered an ensemble of theories in which a single interaction matrix couples together pairs of scalars, where the latter carry $N$ flavours, such that the final state consists of two qudits. For a Gaussian measure over the couplings, the final state arising from the $|00\rangle$ initial state carries non-zero magic in general. Furthermore, for low qudit dimensions $N$, maximisation or minimisation of the magic is associated with regions of high probability in the space of possible theories. This provides a concrete mechanism for how such principles can arise, provided one can motivate the ensemble measure itself. Interestingly, as the qudit dimension increases, the region of high magic becomes decreasingly probable, such that only minimisation of magic remains natural. Another limitation of the above analysis is that the magic in the final state is analysed only for a particular initial state. We examine what happens for more general initial states in the following section.

\subsection{Magic for arbitrary initial stabiliser states}
\label{sec:geninit}

In the previous section, we have examined the final state magic in flavour space generated by an initial state of $|00\rangle$ in the computational basis. This is only one way of defining the magic of scattering, and a more general approach is to consider what happens upon replacing the initial state by an arbitrary stabiliser state. Any such state has zero magic, so that magic occurring in the final state has been explicitly generated by the scattering process itself. Returning to the explicit case of two-qubit scattering ($N=2$ flavours), there are 60 distinct stabiliser states, and one may construct similar histograms to fig.~\ref{fig:histograms} for any such initial state. These stabiliser states are defined with respect to the Pauli operators constructed from the fixed computational basis above. The same set of input preparations is used for every theory in the ensemble. To examine how results for magic depend on the initial state, it is sufficient to consider a single measure, for which we take the Schmidt basis SSRE of fig.~\ref{fig:histograms}(a). One then finds that stabiliser states organise themselves into different classes, only two of which are associated with non-zero magic in the final state. These classes can be understood on the basis of the flavour covariance of the contact amplitude in eq.~(\ref{amp}) and the conjugation invariance of the Gaussian measure in eq.~(\ref{measure}). A collective rotation $U\otimes U$ of the input state can be absorbed into ${\bf H}\to U^\dagger{\bf H}U$, without changing the ensemble distribution of the outgoing Schmidt-basis SSRE. For two qubits, product inputs $|u\rangle \otimes |v \rangle$ are related by such rotations precisely when the squared overlap of their single-qubit factors agrees; i.e.\ they have common $|\langle u | v \rangle|^2$. The 36 product stabilisers therefore fall into three classes, characterised by squared overlaps $1$, $1/2$ and $0$. Members of a class have identical ensemble distributions, although their outgoing magic need not agree within an individual theory.

To quote them in full, we first introduce the states
\begin{equation}
\begin{aligned}
|+\rangle &= \frac{|0\rangle+|1\rangle}{\sqrt{2}},
&
|-\rangle &= \frac{|0\rangle-|1\rangle}{\sqrt{2}},
\\
|+i\rangle &= \frac{|0\rangle+i|1\rangle}{\sqrt{2}},
&
|-i\rangle &= \frac{|0\rangle-i|1\rangle}{\sqrt{2}}.
\end{aligned}
\end{equation}
Then class~I consists of the six product stabiliser states with
identical single-qubit factors:
\begin{equation}
\mathcal{S}_1 =
\left\{
\begin{aligned}
&|0,0\rangle,\quad |1,1\rangle,\\
&|+,+\rangle,\quad |-,-\rangle,\\
&|+i,+i\rangle,\quad |-i,-i\rangle
\end{aligned}
\right\}.
\label{eq:stabiliser-class-1}
\end{equation}
Class~II consists of the 24 product stabiliser states whose
single-qubit factors are eigenstates of different Pauli operators:
\begin{equation}
\mathcal{S}_2 =
\left\{
\begin{aligned}
&|0,+\rangle,\quad |0,-\rangle,\quad
 |1,+\rangle,\quad |1,-\rangle,\\
&|+,0\rangle,\quad |+,1\rangle,\quad
 |-,0\rangle,\quad |-,1\rangle,\\
&|0,+i\rangle,\quad |0,-i\rangle,\quad
 |1,+i\rangle,\quad |1,-i\rangle,\\
&|+i,0\rangle,\quad |+i,1\rangle,\quad
 |-i,0\rangle,\quad |-i,1\rangle,\\
&|+,+i\rangle,\quad |+,-i\rangle,\quad
 |-,+i\rangle,\quad |-,-i\rangle,\\
&|+i,+\rangle,\quad |+i,-\rangle,\quad
 |-i,+\rangle,\quad |-i,-\rangle
\end{aligned}
\right\}.
\label{eq:stabiliser-class-2}
\end{equation}
The remaining six product stabiliser states form class~III: $|0,1\rangle$, $|1,0\rangle$, $|+,-\rangle$, $|-,+\rangle$, $|+i,-i\rangle$ and $|-i,+i\rangle$. Their single-qubit factors are opposite eigenstates of the same Pauli operator. For the $|01\rangle$ representative, eq.~\eqref{amp} gives an unnormalised output coefficient matrix proportional to
\begin{equation}
\mathbf{A}_{\mathbf{H}} \propto 
\begin{pmatrix}
2\kappa ab^* & \lambda+\kappa(|b|^2-a^2)\\ \lambda+\kappa(|b|^2-a^2) & -2\kappa ab
\end{pmatrix},
\end{equation}
using the parametrisation of eq.~\eqref{Hform}, for real $\lambda,\kappa$. The product of this matrix with its Hermitian conjugate is proportional to the identity, and therefore $\rho_A \propto I$. Consequently, every non-zero scattered output is maximally entangled and locally equivalent to a Bell stabiliser state. All six class-III inputs therefore yield zero non-local magic at tree level.

\begin{figure*}[t]
    \centering
    \subfloat[]{\includegraphics[width=\columnwidth]{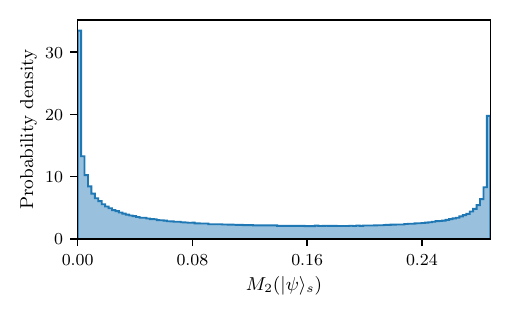}}\hfill
    \subfloat[]{\includegraphics[width=\columnwidth]{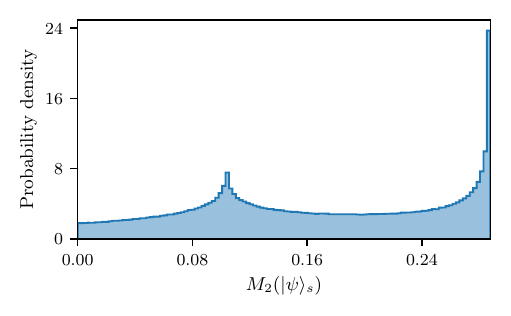}}
    \caption{Distributions of the outgoing Schmidt-basis SSRE in two-qubit scattering in the ensemble of theories defined by eqs.~(\ref{LHdef}, \ref{measure}), with $\beta=0.5$: (a) the class-I representative $|00\rangle$; (b) the class-II representative $|0,+\rangle$. Each histogram contains $2\times10^6$ theories. Other inputs within the same class have identical ensemble distributions, although their magic need not agree within an individual theory.}
    \label{fig:stabclass}
\end{figure*}

The respective profiles of magic (Schmidt-basis SSRE) for classes I and II across the ensemble of theories are shown in fig.~\ref{fig:stabclass}. Results for class~I have already been seen in fig.~\ref{fig:histograms}(a). For initial states in class~II, we see that low magic does not correspond to high probability, but that there is a significant peak at high magic values, which again saturate the upper bound of $\log(4/3)$. Hence, upon defining magic according to initial states in class~II rather than class~I, one would again conclude that maximisation of magic is consistent with regions of high probability in theory space. However, it is not in general the case that the {\it same} theories are associated with high magic in both cases.

\begin{figure}[t]
    \centering
    \includegraphics[width=\columnwidth]{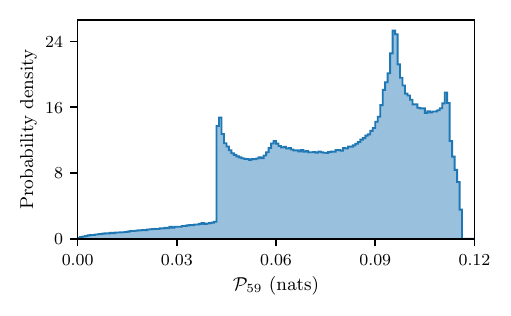}
    \caption{Distribution of the magic power $\mathcal P_{59}$ defined in eq.~\eqref{P59}, for $2\times10^6$ two-qubit theories drawn from the ensemble of eqs.~(\ref{LHdef}, \ref{measure}), with $\beta=0.5$. For each theory, the outgoing Schmidt-basis SSRE is averaged with equal weight over the 59 initial stabiliser states excluding $|\Psi^-\rangle$.}
    \label{fig:magicpower}
\end{figure}

\begin{figure*}[t]
    \centering
    \subfloat[]{\includegraphics[width=\columnwidth]{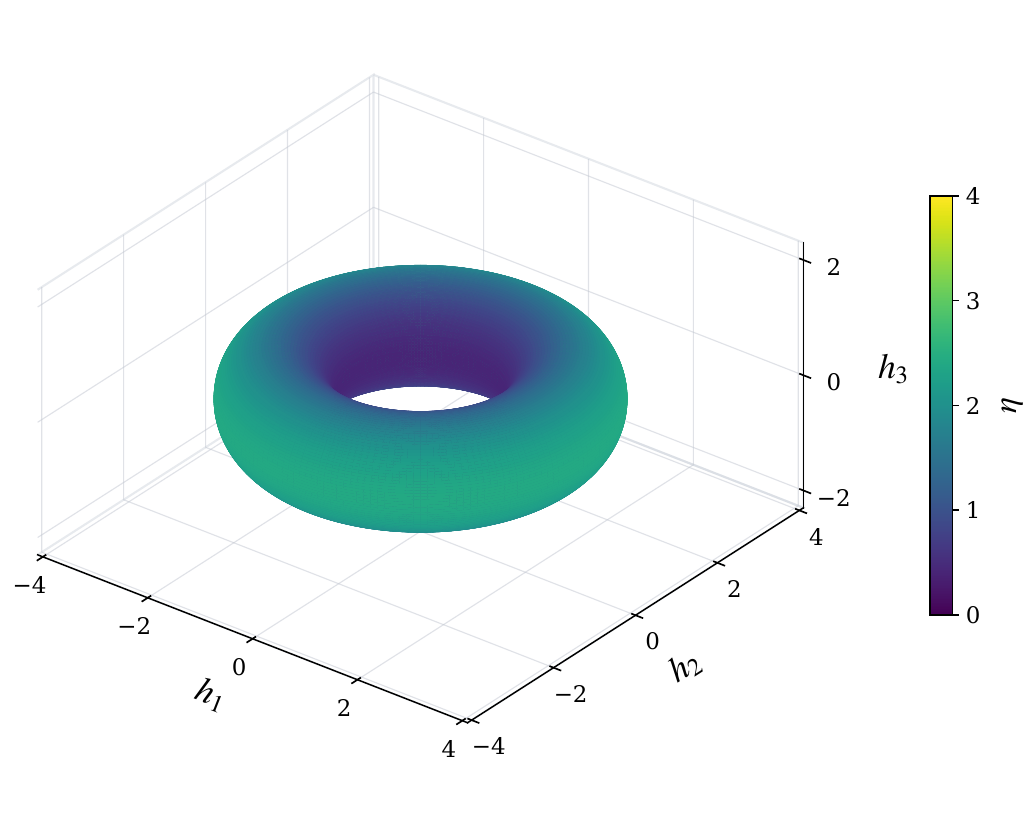}}\hfill
    \subfloat[]{\includegraphics[width=\columnwidth]{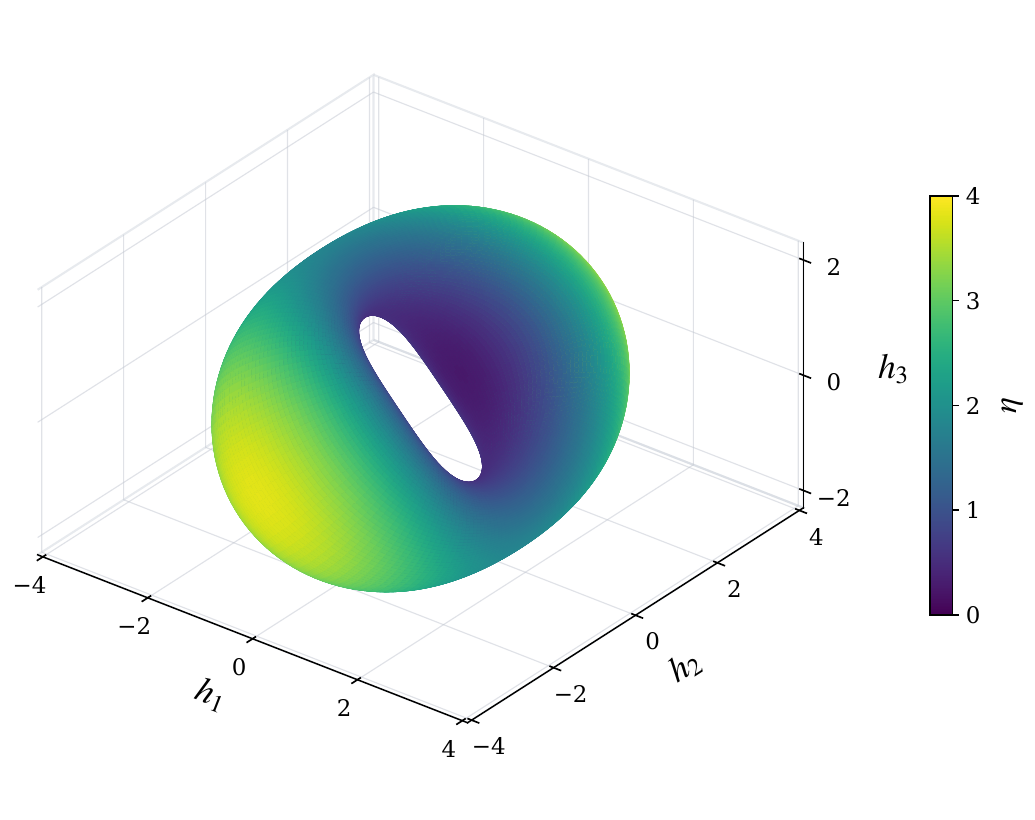}}
    \caption{Surfaces in the coupling space $\{h_a\}$ of eq.~(\ref{Hdef}) where the normalised scattered output attains the maximal Schmidt-basis SSRE $\log(4/3)$: (a) the class-I input $|00\rangle$; (b) the class-II input $|0,+\rangle$. The plots use $\kappa/\lambda=1$ and $\sigma=1$, corresponding to $\beta=0.5$. Colour indicates $\eta=\kappa|\vec h|^2/(4\lambda)$, as defined in eq.~(\ref{etadef}). Other inputs within each class give rotated versions of the corresponding surface.}
    \label{fig:maxsurfaces}
\end{figure*}

To see this, one may plot the profile of the {\it magic power}, defined as an average of the final state magic taken over all possible initial stabiliser states. This was first introduced in refs.~\cite{Leone:2021rzd,Robin:2024oqc} and has been further examined in a scattering context in e.g. refs.~\cite{Gargalionis:2025iqs,Gargalionis:2026onv}. It has also been argued that minimisation of this quantity may provide a useful principle for deriving parameter values in the Standard Model~\cite{Liu:2025bgw,Li:2026zum}. A subtlety in defining the magic power in the present context is that for the initial stabiliser state
\begin{equation}
    |\Psi^-\rangle=\frac{|01\rangle-|10\rangle}{\sqrt{2}},
    \label{Psi-def}
\end{equation}
the final state obtained from eq.~(\ref{amp}) vanishes. Physically, this corresponds to the fact that the connected contribution to the scattering amplitude vanishes at leading order, leaving only the non-connected trivial scattering term in the $S$-matrix. As a result, we average the final state magic over the remaining 59 stabiliser states only, thereby defining the magic power:
\begin{equation}
{\cal P}_{59}=\frac{1}{59}\sum_{\Psi\in S} M_2\left(\left[\frac{\mathcal{M}_{\mathbf{H}}|\Psi\rangle}{\| \mathcal{M}_{\mathbf{H}}|\Psi\rangle \|}\right]_s\right),
\label{P59}
\end{equation}
where
\begin{equation}
S={\rm STAB} \setminus{\{|\Psi^-\rangle\}}
\label{S59}
\end{equation}
is the set of stabiliser states, excluding that of eq.~\eqref{Psi-def}. The distribution of magic power across the ensemble of qubit theories is shown in fig.~\ref{fig:magicpower}, and does not have a clear well-defined peak in probability at either low or high values of magic. Indeed, this rather complicated distribution cannot be easily inferred simply by combining the histograms of fig.~\ref{fig:stabclass}, which lack information about which particular theories contribute to which bins. The fact that different theories are responsible for the high magic peaks in fig.~\ref{fig:stabclass}(a) and (b) will result in the lack of a peak in the magic power plot. It is perhaps still worth mentioning, however, that high magic still corresponds to a region of relatively high probability in theory space, so that maximisation of magic power remains a plausible principle emerging from the family of theories considered here. A more direct demonstration that different subsets of theories give rise to maximum magic for class-I and class-II states is that of fig.~\ref{fig:maxsurfaces}, which shows the particular coupling parameters $\{h_a\}$ that lead to maximum magic for the two classes. One sees that a torus emerges for class-I initial states, whereas the equivalent surface for class-II states is a deformed torus. 


To summarise, in this section we have examined an ensemble of theories involving $N$ flavours of scalar field with a quartic interaction term between pairs of fields. The theories are combined using a Gaussian measure over the coupling matrix, which then gives a concrete playground for exploring how extremisation of QI observables such as magic can arise. We find that, upon choosing particular initial states, maximum (and sometimes minimum) magic is indeed associated with regions of high probability in the space of theories. Different theories can be responsible for high values of magic generated from different initial states, such that averaged measures of magic (such as the magic power) can show a more complex probability distribution. Nevertheless, it remains true, for the theories and measure considered here, that high magic constitutes a region of significant probability in the space of possible theories.

An interesting feature of the above analysis is that the typical magic of final states in the ensemble of theories is not the same as the magic of the average final state, which was seen to be zero above. This suggests another mechanism by which the magic of final states can be reduced, which we explore in the following section.

\section{Generalisation to multiple interactions}
\label{sec:manyH}

The theory of eq.~(\ref{LHdef}) contains a single $\mathbf{H}$-type interaction coupling together pairs of flavoured scalar fields. In this section, we examine the implications of generalising this to include an arbitrary number $R$ of such interactions, such that the Lagrangian density of eq.~(\ref{LHdef}) is replaced by 
\begin{equation}
\begin{aligned}
{\cal L}_{{\bf H},R} &=\partial_\mu \phi^\dag_i \partial^\mu \phi_i -m^2 \phi^\dag_i \phi_i \\
&\qquad -\lambda(\phi^\dag_i\phi_i)^2-\frac \kappa R \sum_{n = 1}^R(\phi^\dag_i {\bf H}^{(n)}_{ij} \phi_j)^2
\label{LHndef}
\end{aligned}
\end{equation}
with implied sums over repeated indices. Compared to eq.~(\ref{LHdef}), we now have $R$ separate interactions of similar type, where the normalisation of the total interaction term by $R$ ensures that the combined effect of all interactions remains similar in size as $R$ increases.
Similarly to the previous section, we will consider an ensemble of such theories, and we will weight each individual coupling matrix ${\bf H}^{(n)}=h_a^{(n)} {\bf T}^a$ according to the Gaussian measure of eq.~(\ref{measure}), assuming a common parameter $\sigma$ for all coupling matrices. From eq.~(\ref{LHndef}), the scattering amplitude of eq.~(\ref{amp}) is generalised to
\begin{align}
\begin{split}
{\cal M}_{ij\rightarrow kl}
&= -2\Bigg[\lambda(\delta_{ki}\delta_{lj} +\delta_{kj}\delta_{li})  \\
&\qquad\quad + \frac{\kappa}{R}\sum_n(H^{(n)}_{ki}H^{(n)}_{lj} +H^{(n)}_{kj}H^{(n)}_{li})\Bigg].
\label{ampR}
\end{split}
\end{align}
One then finds that the final state corresponding to an initial state of $|00\rangle$ is
\begin{align}
\begin{split}
|\psi_{{\bf H};R}\rangle
&= \frac{1}{\sqrt{q_{R}}}
\Bigg[\lambda|00\rangle+\frac{\kappa}{R}\sum_{n = 1}^R({\bf H}^{(n)}|0\rangle\otimes {\bf H}^{(n)}|0\rangle)\Bigg],
\label{psiHR}
\end{split}
\end{align}
where
\begin{equation}
q_R=\lambda^2+\frac{2\lambda\kappa}{R}\sum_{n}\left(
H_{00}^{(n)}\right)^2+\frac{\kappa^2}{R^2}\sum_{m,n}
\left[\langle 0|{\bf H}^{(m)\dagger}{\bf H}^{(n)}|0\rangle\right]^2.
\label{qRdef}
\end{equation}
The final state \eqref{psiHR} and the normalization \eqref{qRdef} motivate our $1 / R$ scaling for the coupling.
To see how, consider the total contribution from scattering via the $\mathbf H^{(n)}$ interactions in the large-$R$ limit:
\begin{align}
\begin{split}
&\frac{\kappa^2}{R^2}\sum_{m,n} \left[\langle 0|{\bf H}^{(m)\dagger}{\bf H}^{(n)}|0\rangle\right]^2\\
&\qquad \propto \frac{\kappa^2}{R^2}\sum_{m,n,j,k} \left(\bar H^{(m)}_{j0} H^{(n)}_{j0} \bar H^{(m)}_{k0} H^{(n)}_{k0}\right) \\
&\qquad\sim \kappa^2 \sigma^4 \left(1 + \frac {N^2} R \right)
\end{split}
\end{align}
where we have dropped terms subleading in $R$ or $N$, and the bar denotes complex conjugation.
The first term comes from the real $j = k = 0$ terms in the sum;
the second comes from central-limiting behaviour of the $m = n$, general $j,k$ terms.
In the $N \to \infty$, fixed-$R$ limit this recovers the scaling of the single scattering interaction,
but in this section we choose to take $R \to \infty$ with $N$ fixed---hence the $1/R$ scaling.

The same logic that leads to the $1/R$ scaling of the coupling also gives that the scattered state approaches $\ket{00}$ in the large-$R$ limit.
To see this, write the state
\begin{align}
\begin{split}
|\psi_{{\bf H};R}\rangle
&= \frac{1}{\sqrt{q_{R}}}
\Bigg[\lambda|00\rangle+\frac{\kappa}{R}\sum_{n = 1}^R \sum_{j,k = 0}^{N-1}H^{(n)}_{j0} H^{(n)}_{k0} \ket{jk}\Bigg]\;.
\end{split}
\end{align}
Each matrix element $H^{(m)}_{j0}$ is isotropically distributed in $\mathds C$ for $j \ne 0$, but is in $\mathds R$ for $j = 0$ by hermiticity of the $\mathbf H^{(m)}$. So the $R$ $j = k = 0$ terms in the sum are all $\sim \sigma^2$ and positive;
meanwhile the $R$ terms for each $j,k \ne 0$ are central limiting, so
\begin{align}
\begin{split}
|\psi_{{\bf H};R}\rangle
&= \frac{1}{\sqrt{q_{R}}}
\Big[\lambda|00\rangle+\kappa \sigma^2/2\ket{00} + \mathcal{O}(N/\sqrt{R})\big]\;.
\label{eq:largeR-00}
\end{split}
\end{align}
We can already see, therefore, that if we take $R$ large at fixed $N$,
the scattered state $\psi_{{\bf H};R} \sim \ket{00}$ is a Clifford state, indeed an unentangled state,
so the magic will be zero.

\begin{figure*}[t]
    \centering
    \includegraphics[width=1.8\columnwidth]{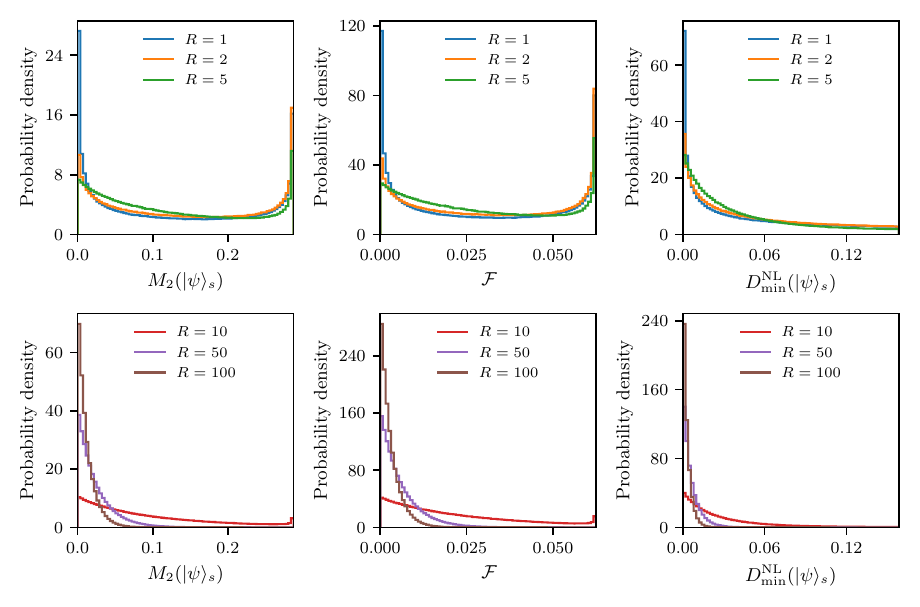}
    \caption{Distributions of outgoing QI measures for the initial state $|00\rangle$ in two-qubit scattering with $R$ independent random interaction matrices, as defined in eqs.~(\ref{LHndef}, \ref{measure}). The coefficient of each flavour-dependent quartic term is $\kappa/R$, with $\beta=\kappa\sigma^2/(2\lambda)=0.5$. The columns show, from left to right, the Schmidt-basis SSRE, antiflatness, and NMRE. Each histogram contains $2\times10^6$ theories at the indicated $R$.} 
    \label{fig:histogramsR}
\end{figure*}

Focusing explicitly on the qubit case ($N=2$), we can precisely calculate  the various QI measures of eqs.~(\ref{M2schmidt}, \ref{antiflatness}, \ref{DLresult}), by appropriately generalizing $C_H$. To find the latter, let us first parametrise each coupling matrix as
\begin{equation}
{\bf H}^{(n)}=\left(
\begin{array}{cc}
a_n & b_n^* \\ b_n & -a_n 
\end{array}\right),\quad a_n=\frac{h_3^{(n)}}{2},\quad
b_n=\frac{h_1^{(n)}+ih_2^{(n)}}{2}.
\label{Hnparam}
\end{equation}
Then the equivalent of the coefficient matrix of eq.~(\ref{AHdef}) is found to be
\begin{equation}
    {\bf A}_{{\bf H};R}=\frac{1}{\sqrt{q_R}}\left(\begin{array}{cc}
    \lambda+\kappa X_R & \kappa Y_R \\
    \kappa Y_R & \kappa Z_R
    \end{array}\right),
    \label{AHR}
\end{equation}
where we have defined
\begin{equation}
X_R=\frac{1}{R}\sum_{n=1}^R a_n^2,\quad
Y_R=\frac{1}{R}\sum_{n=1}^R a_n b_n,\quad
Z_R=\frac{1}{R}\sum_{n=1}^R b_n^2.
    \label{XYZR}
\end{equation}
The eigenvalues of the reduced density matrix for qubit A again take the form of eq.~(\ref{rpmdef}), where $C_H$ turns out to be replaced by 
\begin{equation}
    C_{H;R}=\frac{2\kappa|(\lambda+\kappa X_R)Z_R-\kappa Y_R^2|}
    {q_R}.
    \label{CHRdef}
\end{equation}
One can then construct histograms analogous to fig.~\ref{fig:histograms}, and the results are shown in fig.~\ref{fig:histogramsR} for  $\beta=0.5$, where the latter quantity is as defined in eq.~(\ref{betadef}). Values of $R$ from 1 to 100 are shown, where $R=1$ corresponds to the single interaction case of fig.~\ref{fig:histograms}. A notable feature is that, as $R$ increases, the region of high magic disappears. Thus, maximisation of magic ceases to be a natural principle as the number of interactions becomes large. 
\begin{figure*}[t]
    \centering
    \includegraphics[width=1.8\columnwidth]{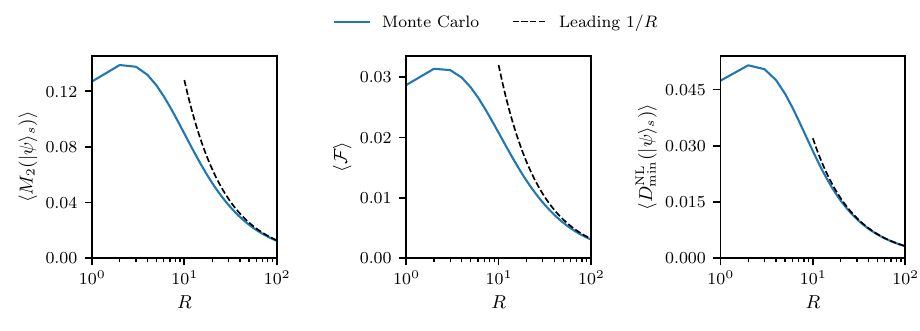}
    \caption{Ensemble means of the outgoing QI measures for the initial state $|00\rangle$ in two-qubit scattering, with $R$ independent interaction matrices and coupling $\kappa/R$ per flavour-dependent quartic term. Here $\beta=\kappa\sigma^2/(2\lambda)=0.5$. From left to right, the panels show the Schmidt-basis SSRE, antiflatness, and NMRE. Dashed curves give the leading large-$R$ expressions in eq.~(\ref{QIlims}), namely $1.28/R$, $0.32/R$, and $0.32/R$, respectively.}
    \label{fig:meansR}
\end{figure*}

\begin{figure*}
    \centering
    \includegraphics[width=1.8\columnwidth]{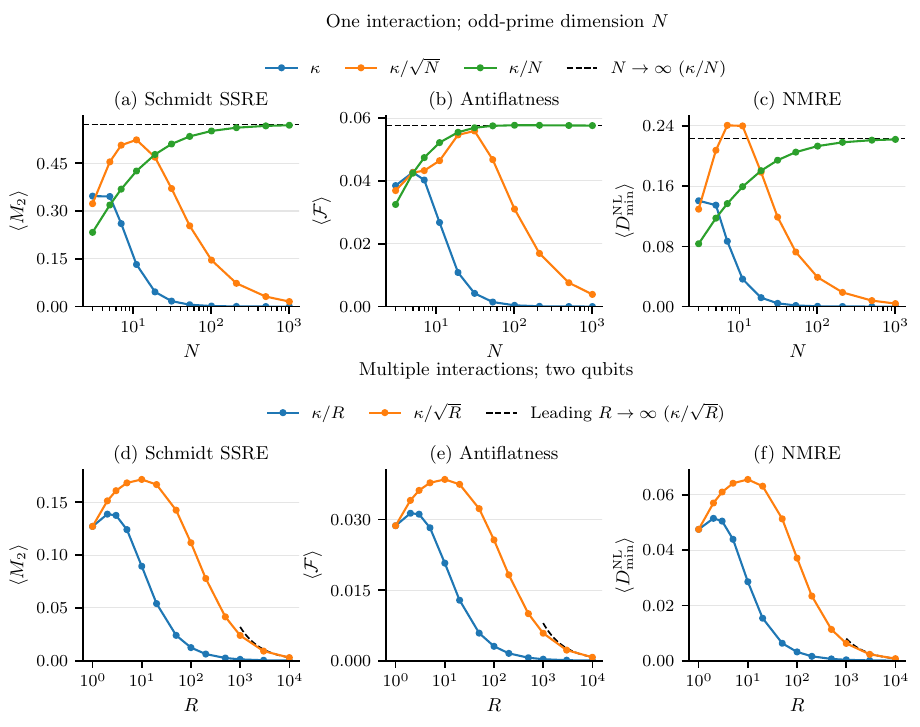}
    \caption{Ensemble means of outgoing QI measures for the initial state $|00\rangle$, comparing different coupling scalings. Panels (a)--(c) show a single random interaction in prime flavour dimension $N$, with coupling $\kappa$, $\kappa/\sqrt N$, or $\kappa/N$. Panels (d)--(f) show two-qubit scattering with $R$ independent random interactions, with coupling $\kappa/R$ or $\kappa/\sqrt R$ per flavour-dependent quartic term. Here $\kappa$ denotes the reference coupling before rescaling, and $\beta_0=\kappa\sigma^2/(2\lambda)=0.5$ is held fixed. Each mean uses $2\times10^6$ theories. The upper dashed lines give the $N\to\infty$ limits for the $\kappa/N$ prescription: $\log(625/353)$, $36/625$, and $\log(5/4)$ in panels (a), (b), and (c), respectively. The lower dashed curves give the leading large-$R$ behaviour for the $\kappa/\sqrt R$ prescription: $32/R$, $8/R$, and $8/R$ in panels (d), (e), and (f), respectively.}
    \label{fig:scaling}
\end{figure*}

This can also be seen in fig.~\ref{fig:meansR}, which shows the mean of each QI measure over the entire ensemble, for different numbers of interactions $R$. One sees that the mean QI measures rise slightly from $R=1$, before decaying to zero, consistent with fig.~\ref{fig:histogramsR}. In fact, each measure is found to be $\propto R^{-1}$ at large $R$, as shown in the plots, and which may be derived as follows. First, one may show that the Gaussian measure of eq.~(\ref{measure}) applied to each coupling matrix implies the following large $R$ ensemble average for $C_{H;R}^2$:
\begin{equation}
\langle C_{H;R}^2\rangle \xrightarrow{R\rightarrow\infty} 
\frac{32\beta^2}{(\beta+2)^2 R}.
\label{CHRlim}
\end{equation}
One may then expand each quantum information measure from eqs.~(\ref{M2schmidt}, \ref{antiflatness}, \ref{DNLres}):
\begin{align}
     M_2(|\psi\rangle_s)=C_{H;R}^2+{\cal O}(C_{H;R}^4);\notag\\
    {\cal F}=\frac{C_{H;R}^2}{4}+{\cal O}(C_{H;R}^4);\notag\\
    D^{\rm NL}_{\rm min}(|\psi\rangle_s)=
    \frac{C_{H;R}^2}{4}+{\cal O}(C_{H;R}^4).
    \label{QIexpand}
\end{align}
Combining these expressions with eq.~(\ref{CHRlim}) gives
\begin{equation}
  \langle{\cal F}\rangle\sim 
 \langle D^{\rm NL}_{\rm min}(|\psi\rangle_s)\rangle
  \sim \frac{\langle M_2(|\psi\rangle_s)\rangle}{4}
  \sim \frac{8\beta^2}{(\beta+2)^2R}.
  \label{QIlims}
\end{equation}
These are the dashed curves shown in fig.~\ref{fig:meansR}, which can indeed be seen to converge to the exact results. Hence, the region of probability associated with high magic indeed vanishes as $R\rightarrow\infty$. It is in fact possible to explain this behaviour by appealing to the above-mentioned fact that, in theories with a single coupling matrix, the average final state has zero magic. The effect of including multiple interactions is such as to mimic the ensemble averaging in a single-interaction theory, which therefore decreases the magic.
To see this more precisely, let us write the final state for $R=1$ with a particular scattering matrix $\mathbf H^{(n)}$ as
\begin{equation}
    |\Psi_1^{(n)}\rangle\propto \lambda |00\rangle + \kappa ({\bf H}^{(n)}|0\rangle\otimes
    {\bf H}^{(n)}|0\rangle).
    \label{psifinal}
\end{equation}
Then the final state for general $R$ takes the form
\begin{align}
\begin{split}
|\Psi_R\rangle&\propto \lambda |00\rangle +\frac{\kappa}{R}
\sum_{n=1}^R ({\bf H}^{(n)}|0\rangle\otimes
    {\bf H}^{(n)}|0\rangle)\\
    &\propto \frac{1}{R}\sum_{n=1}^R |\Psi_1^{(n)}\rangle\\
    &\propto \ket{00}\;,
    \label{Rav}
    \end{split}
\end{align}
where the last line follows just as in \eqref{eq:largeR-00}: the amplitudes to scatter onto the $\ket{00}$ state are positive, so interfere constructively;
amplitudes to scatter onto the other states interfere at random, hence---largely---destructively.
This ultimately comes from the particle-interchange symmetry of our Lagrangian:
that is why the amplitude of $\ket{00}$ is $H_{00}^2 \ge 0$.
In words: the scattering amplitude in a theory with $R$ interactions is the mean of $R$ independently sampled single-interaction amplitudes. As $R\rightarrow\infty$, this becomes a full ensemble average of wavefunctions, and due to the particle-exchange symmetry, the magic tends to zero. 

Our above analysis concludes that regions of high probability associated with high magic values disappear in two circumstances: (i) increasing qudit dimension with a single interaction; (ii) increasing number of interactions for fixed qudit size (e.g. qubits).
Both of these conclusions are themselves sensitive to how the interaction scales with qudit dimensions $N$ or interaction number $R$.
One can motivate different choices---for example, we above argued that a normalisation constraint militates towards $\kappa = \tilde \kappa / N$ with a $\tilde \kappa$ fixed in $N$. Different scaling choices will lead to different conclusions, and are useful to systematically explore this in order to map out when maximisation of magic appears naturally, or otherwise. In figure~\ref{fig:scaling}, we show the ensemble averaged results for the three QI measures considered throughout, for both cases (i) and (ii) above, and for different scalings of the interaction term in eqs.~(\ref{LHdef}, \ref{LHndef}). In the upper plots, the normalisation of the interaction term in eq.~(\ref{LHdef}) is modified according to the two alternative choices
\begin{displaymath}
    \kappa\rightarrow \frac{\kappa}{\sqrt{N}},\quad
    \kappa\rightarrow \frac{\kappa}{N},
\end{displaymath}
with the aim of seeing whether the dominance of the interaction term (which ultimately leads to a product final state, and hence zero magic) is reduced. Indeed this occurs: for the square root scaling, there is a greater rise in average magic as qudit dimension increases, before it ultimately falls for large $N$. For the $1/N$ scaling, the average magic is monotonically increasing, and asymptotes to a fixed value as $N\rightarrow\infty$. In the lower plots, results for average magic are shown for the original multiple interaction theory of eq.~(\ref{LHndef}), as well as an alternative interaction term with coupling $\kappa/\sqrt{R}$. In the latter case, the average magic first increases more substantially with $R$, but ultimately still falls to zero. These results bolster the view that, at least in the types of theory considered here, maximisation of magic emerges upon making very particular choices for how couplings are defined. Nevertheless, considering ensembles of theories with a well-motivated measure provides a highly systematic way to probe the origin of such principles.

\section{Conclusions}
\label{sec:conclude}

A number of works have recently examined how extremisation of quantum information measures such as non-stabiliserness (``magic") may explain the observed structure of fundamental physics theories~\cite{Beane:2018oxh,Low:2021ufv,Liu:2022grf,Carena:2023vjc,Liu:2023bnr,Hu:2024hex,Chang:2024wrx,Kowalska:2024kbs,McGinnis:2025brt,Busoni:2025dns,Carena:2025wyh,Hu:2025lua,McGinnis:2025iab,McGinnis:2025xgt,Li:2026kha,Low:2026evp,Li:2026udy,Kanemura:2026won,Low:2026oyf, Low:2026kxb,Low:2026mxh}. Motivated by such studies, we have set out in this paper to explore a potential origin for such extremisation principles. To this end, we considered a toy theory involving $N$ flavoured scalar particles, and combined such theories with a Gaussian measure over the set of possible coupling matrices. We then examined various QI measures of the magic in the final state that arises from $2\rightarrow 2$ scattering, including the Second Stabiliser R\'{e}nyi Entropy (SSRE) in the Schmidt basis, the antiflatness, and the non-local minimum relative entropy of non-stabiliserness (NMRE). More specifically, we presented results for how these quantities are distributed across the ensemble. For the $|00\rangle$ initial state, clear peaks in probability are observed for two-qubit scattering at low and high values of magic, providing some justification for how extremisation principles can emerge. Interestingly, the typical magic associated with the final state differs from the magic of the average final state, where the latter in fact has zero magic (as measured by the magic of formation of ref.~\cite{Viscardi:2026oos}). 

Further investigation reveals how the association of high probability with extremal magic can depend on various parameters and assumptions. Changing the initial state to be any of the possible 30 initial stabiliser states associated with non-trivial magic (at leading order in QFT perturbation theory) also leads to maximisation of magic as a natural principle. In all cases, the highest values of the magic across the ensemble saturate the theoretical upper bound (of the Schmidt basis SSRE) of $\log(4/3)$. However, different theories from the ensemble lead to maximal magic for different initial stabiliser states. Thus, when the magic is averaged over all initial stabiliser states, the probability distribution for the subsequent magic power is more complex. Its mode is not at the maximum possible value, although it nevertheless remains true that high magic power is associated with a high probability region in the space of possible theories. 

Maximisation of magic ceases to be a natural principle if one moves from qubits to higher-dimensional qudits. In other words, the region of high probability at high magic values disappears, and one can trace this to the emergence of a particular product final state as the qudit dimension $N$ becomes large. A similar situation occurs if one replaces the single interaction in the original theory with an arbitrary number $R$ of such interactions. 

It goes almost without saying that our results will depend on the probability distribution entering the measure for combining theories, and we have used a Gaussian as a natural choice for a first case study. It would be interesting in future to study  theories with a range of alternative measures, to pin down how such assumptions affect the naturalness (or otherwise) of magic extremisation principles. It would be especially interesting to develop direct phenomenological motivations for picking out particular measures, which may arise e.g. from spontaneous symmetry breaking. 

The study of QI quantities in particle scattering, and how their extremisation is related to theoretical structures, is in its infancy. We hope that our paper provides useful methods and results, that will guide the investigation of these issues in future.

\section*{Acknowledgements}
We thank ECT* for support at the Workshop ``Many-Body Quantum Magic 2026'' during which this work was initiated and developed,
and Andrew Hallam, Ryan Smith, and Peter Love for helpful conversations during that workshop.
CDW (American) is grateful to Charlie Shakeshaft and Harry J.D. Miller for helpful conversations in a related collaboration;
this work was performed while he held an NRC Research Associateship award at the United States Naval Research Laboratory.
CDW (British) acknowledges funding from the UK Science and Technology Facilities Council (STFC) grant ST/X00063X/1 ("Amplitudes, Strings and Duality"). MJW and JG are supported by the Australian Research Council grant CE200100008. We acknowledge the use of OpenAI’s GPT-6 and GPT-6.2 Astra for assistance with technical clarification, analytical calculations and cross-checks, development and debugging of code, and the preparation and refinement of figures. All results remain the responsibility of the authors.

\bibliography{main}

\end{document}